\documentclass[
 preprint,
 superscriptaddress,
 amsmath,amssymb,
aps,
]{revtex4-1}

\usepackage{graphicx}
\usepackage{dcolumn}
\usepackage{bm}
\usepackage{xcolor}
\usepackage{tabularray}

\makeatletter
\long\def\@makecaption#1#2{%
  \vskip\abovecaptionskip
  \small
  \leftskip=0pt\rightskip=0pt\parfillskip=0pt plus 1fil
  \textbf{#1$~\boldsymbol{\mid}$}~#2\par
  \vskip\belowcaptionskip}
\makeatother

\begin{document}

\title{Mapping Molecular Vibrations to Composition-Dependent Properties of Concentrated Electrolytes}

\author{Daniel M. Markiewitz\footnote[1]{These two authors contributed equally to this work.}}
\affiliation{Department of Chemical Engineering, Massachusetts Institute of Technology, Cambridge, Massachusetts  02139, USA}

\author{Dhyllan A. Skiba\footnotemark[1]}
\affiliation{Department of Mechanical Engineering, Massachusetts Institute of Technology, Cambridge, Massachusetts  02139, USA}

\author{Martin Z. Bazant}
\email{e-mail: bazant@mit.edu}
\affiliation{Department of Chemical Engineering, Massachusetts Institute of Technology, Cambridge, Massachusetts  02139, USA}
\affiliation{Department of Mathematics, Massachusetts Institute of Technology, Cambridge, Massachusetts 02139, USA}

\author{Betar M. Gallant}
\email{e-mail: bgallant@mit.edu}
\affiliation{Department of Mechanical Engineering, Massachusetts Institute of Technology, Cambridge, Massachusetts  02139, USA}

\date{\today}

\begin{abstract}

Electrolyte engineering has been a key contributor to the development of state-of-the-art Li-ion and Li-metal batteries. While much research has focused on local structuring, especially in concentrated electrolytes, there is relatively limited understanding of how microscopic structure connects to emergent properties such as diffusivity and dielectric permittivity, which are essential to battery design. Here, we introduce a mathematical framework combining mean-field associating site thermodynamics (MFAST) and cluster effective medium (CEM) theory for the analysis of vibrational spectra of concentrated electrolytes---mapping local molecular structuring to compositional variations of several engineering-relevant electrolyte properties. For a representative set of solvent-in-salt electrolytes, we are able to accurately predict molecular diffusivities and dielectric permittivity across a wide range of concentrations, given only the limiting values for dilute and super-concentrated solutions and no adjustable parameters. Going beyond CEM theory, we demonstrate through the use of dilute-electrolyte theories with effective bulk properties that we achieve semi-quantitative prediction of ionic conductivity and viscosity up to nearly saturated concentrations. The mapping of vibrational spectra to the composition-dependent macroscopic properties enables rational design of electrolyte functionality, unlocking the ability to predict performance based on streamlined data inputs.

\end{abstract}

\maketitle
 
\section{Introduction}

The design of liquid electrolytes remains one of the central challenges in improving the performance, lifetime, and safety of batteries. While the main purpose of the electrolyte is to conduct ions (while blocking electrons), it must also crucially maintain stability at highly reactive electrode interfaces. For Li-ion and Li-metal battery electrolytes, one of the leading paradigms to enhance interfacial stability involves the promotion of cation-anion pairing and the suppression of free solvent species. This has led to the development of high concentration~\cite{yamada2014unusual,Suo2015} and localized high-concentration electrolytes~\cite{efaw2023localized,Cao2021ReviewLHCE}. Solvent-in-salt electrolytes (SiSEs) represent an extreme realization of this design strategy in which very high salt concentrations greatly enhance the electrochemical stability of the solvent~\cite{yamada2014unusual,Suo2015,Yamada2015Superconcentrated}, though high concentrations tend to coincide with decreased ionic conductivity, increased viscosity, and slower ion transport. 

Researchers have widely explored how molecular structuring of concentrated electrolytes relates to electrochemical stability~\cite{borodin2020uncharted,mceldrew2021ion,stevenson2026evidence}. This problem is tractable because the oxidation/reduction of ion-coordinated species that dominate reactivity relate explicitly to their local environments. On the other hand, understanding how local environments relate to a myriad of other critical bulk electrolyte properties has remained a challenge because of the wide range of length- and time- scales present~\cite{stevenson2026evidence}. Molecular dynamics (MD) offers a computational path to bridge these scales, providing both quasi-equilibrium local environments and statistics of macroscopic properties of electrolytes. Recently, {\it ab initio} MD approaches have been accelerated while preserving accuracy by machine-learned interatomic potentials (MLIP)~\cite{ju2025application,gong2025predictive}. 
Nevertheless, it remains computationally expensive to equilibrate simulations of concentrated electrolytes, and some fine tuning of the force field or charge scaling may be required to provide predictions consistent with experimental observations~\cite{leontyev2011accounting,biriukov2022good,efaw2023localized}, even with MLIPs~\cite{ju2025application,gong2025predictive}. 

The need to develop a theoretical framework that can predict both local structuring and its connection to macroscopic properties in highly concentrated electrolytes has become increasingly apparent~\cite{ko2026electrolyte,yang2026unified}. Recently developed statistical models of ion-solvent clusters built upon short-range associations have addressed the first challenge by accurately predicting ionic aggregation~\cite{mceldrew2020theory,mceldrew2021ion,McEldrewsalt2021,mceldrew2021correlated} and solvation structures~\cite{goodwin2023theory,goodwin2025theory}, albeit using MD simulations to extract short-range association probabilities and inheriting the associated challenges. Meanwhile, predicting macroscopic properties of concentrated electrolytes from molecular information has remained out of reach. 

Here, we establish an experimental and theoretical framework that maps {\it experimentally} determined short-range associations to variations in macroscopic properties. By leveraging vibrational spectroscopy to directly probe short-range associations, which is fast, accessible, and widely used to study electrolyte structure, we circumvent reliance on MD. We demonstrate our approach by collecting vibrational spectra of four SiSEs: three Li-based water-in-salt electrolytes (WiSEs) and one Li-based acetonitrile-in-salt electrolyte. We introduce two classes of models to span the scales from molecular to macroscopic properties: 1) we process the short-range associations with a simplified model of Mean-Field Associating Site Thermodynamics (MFAST) to determine the relative Gibbs free energies of cation-anion and cation-solvent associations; and 2) we introduce Cluster Effective Medium (CEM) theory to predict macroscopic properties by viewing clusters as continuum domains with distinct single-phase properties comprising a multiphase composite material, as rigorously formalized in two companion papers~\cite{Compan_PRL,Compan_PRE}. We use the MFAST-CEM framework to accurately predict dielectric permittivity and molecular diffusivities and semi-quantitatively capture trends in the ionic conductivity and viscosity in concentrated electrolytes. Overall, our experimental-theoretical framework enables accurate prediction of diverse electrolyte properties from their molecular vibrational signatures, unlocking a path for rational and rapid design of concentrated electrolytes.

\section{ Theory }

Our theoretical framework relies on knowing the distribution of “free” species without any ionic associations, and “associated" species which comprise “clusters" with one or more ionic associations. This distribution is quantified through the “free likelihood" of each species, $\mathcal{P}_i(0)$, defined as the probability of species $i$ having no ionic associations. From the free likelihoods, one can apply MFAST and CEM theory as depicted in Figure \ref{fig:Schematic}.

The central perspective of site association in MFAST theory (red arrows in Figure \ref{fig:Schematic}) extends concepts of Flory~\cite{flory1953principles}, Stockmayer~\cite{stockmayer1943theory}, and Tanaka~\cite{tanaka1989} in polymer physics to clusters of ions and solvent molecules in concentrated electrolytes~\cite{mceldrew2020theory,mceldrew2021ion}. MFAST considers each electrolyte component as possessing a pre-determined functionality ($f_i$), which captures the number of available sites for short-range associations with analogous sites of opposite charge on other molecules. This assumption reflects steric constraints as well as the dominant short-range Coulomb correlations in concentrated electrolytes, ionic liquids, molten salts, and WiSEs, which strongly favor alternating-charge “spin-glass" ordering~\cite{levy2019spin}. As such, MFAST loses accuracy in more dilute electrolytes ($\lesssim$ 2 m), where mean-field long-range electrostatics dominate charge screening~\cite{mceldrew2021ion}. 

For simplicity, MFAST theory assumes identical sites on each molecule which form independent, random associations with sites on other molecules. These associations are governed by the pair-wise association probability, $p_{ij}$, for a site on species $i$ to be occupied by a site on species $j$, and vice versa. The free likelihoods, $\mathcal{P}_i(0)$, are then related to $p_{ij}$ through multinomial statistics: $\mathcal{P}_i(0) = (1-p_{i+}-p_{i-})^{f_i}$. By further asserting conservation of associations and a set of mass action laws, a closed system of algebraic equations then determines the association probabilities, as well as the Gibbs free energy of forming each short-range association ($\Delta g_{ij}$) (Supplemental Discussion 1): 
\begin{equation}
    \begin{cases}
    f_i c_i p_{ij} = f_j c_j p_{ji} = c_{ij}
    \\
    K_{ij} = \exp\left(-\frac{\Delta g_{ij}}{k_B T}\right) = \Gamma_{ij}\frac{c_{ij}}{c_{i\o} c_{j\o}}
    \end{cases}
\end{equation}
\noindent
where $c_i$ and $c_j$ are the total concentrations of species $i$ and $j$; $c_{ij}$ is the concentration of $ij$ site-site associations; $K_{ij}$ is the equilibrium constant of the association; $\Gamma_{ij}$ is the quotient of activity coefficients; and $c_{i\o}$ and $c_{j\o}$ are the concentrations of open sites of species $i$ and $j$, respectively. Here, site-independence can be used to calculate the open site concentrations: $c_{i\o} = f_ic_i(1-\sum_kp_{ik})$. In prior work using equivalent formulation to MFAST under the assumption of incompressibility, this model has been shown to predict variations in $p_{ij}$ with species concentration in excellent agreement with MD simulations~\cite{mceldrew2020theory,mceldrew2021ion}. 

Given the cluster distributions and their estimated volume fractions, CEM theory provides a critical link between $\mathcal{P}_i(0)$ and macroscopic electrolyte properties (blue arrows in Figure \ref{fig:Schematic}). The key hypothesis assets that a concentrated electrolyte behaves like a composite medium, where each type of cluster comprises a pure phase with its own distinct properties that can be averaged by classical effective medium approximations~\cite{torquato2002random} (Supplemental Discussion 2). For example, the free-species domain, which disappears with increasing salt concentration, is assumed to maintain the same, known properties of a dilute electrolyte, such as single-ion diffusivity and dielectric constant in free solvent. Examples of cluster-domain properties are given below. See our companion papers for further details on CEM theory~\cite{Compan_PRL,Compan_PRE}. Together, MFAST theory with CEM theory generates the MFAST-CEM framework for composition-dependent property predictions based on short-range associations.

\section{Molecular Associations from Vibrational Spectroscopy}

Here we demonstrate that experimental vibrational spectra---which contain the necessary information on free and associated molecules---can be used to determine $\mathcal{P}_i(0)$. Raman spectroscopy and Fourier transform infrared spectroscopy (FTIR) have been used extensively throughout electrolyte research to quantify degrees of ion-pairing and ion solvation~\cite{borodin2017liquid,efaw2023localized}, but have only rarely been analyzed in such a way as to extract quantitative solvation thermodynamics~\cite{Petrowsky2006thermodynamics,lai2025linking}. 

\begin{figure}[h!]
     \centering
     \includegraphics[width=1\textwidth]{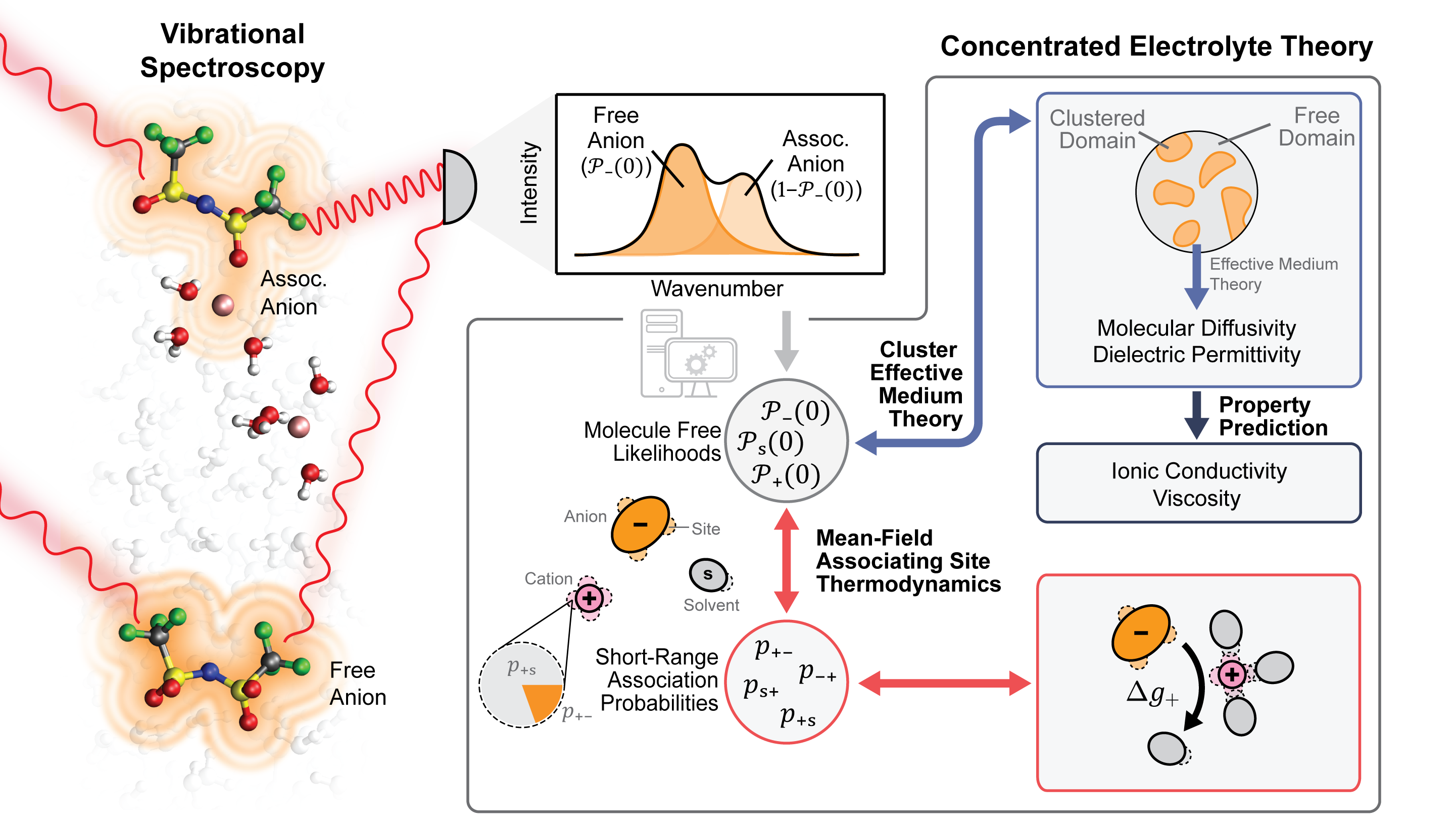}
          \caption{\textbf{From vibrational spectroscopy to physical properties.} Illustrated here is the experimental-theoretical framework for electrolyte property prediction from microscopic short-range interactions. Using vibrational spectroscopy, one can extract association probabilities. Then, leveraging Mean-field Associating Site Thermodynamics (MFAST) one can quantify the Gibbs free energy of solvent-anion displacement around the cation. Finally, using the Cluster Effective Medium (CEM) theory one can obtain macroscopic property predictions for the sampled electrolytes.}
     \label{fig:Schematic}
\end{figure}

Our overall approach is outlined in Figure \ref{fig:Schematic}. Vibrational spectra for a given electrolyte are first deconvoluted to determine of the intensity ratio of “free” and “associated” vibrational modes and then used to calculate the free likelihoods, $\mathcal{P}_i(0)$. Unfortunately, not every species will have active vibrational modes that shift with associations, resulting in some unknown values of $\mathcal{P}_i(0)$ and an underdetermined system of equations within MFAST. For example, in the WiSEs investigated in this work, only the anion has distinguishable “free” and “associated” vibrational modes. To close the system, there are various approximations that make the problem well-posed (Supplemental Discussion 3.D). In this work, we adopt 1) the sticky cation approximation, which requires that the sites on the cation are always occupied ($\sum_i p_{+i} =  1$), and we neglect 2) the solvent-anion associations ($p_{s-} = p_{-s} = 0$) since their interactions are typically weaker than cation-anion and cation-solvent associations, which is generally valid for charge-delocalized fluorinated anions~\cite{skiba2025correlated, Groves2025WiSESolvation}. With these approximations, the system of equations can close and fully determine the free likelihoods, $\mathcal{P}_i(0)$ (Supplemental Discussion 3). Once validated, this simple analysis unifies experimental vibrational activities with macroscopic electrolyte properties over a wide range of concentrations.

To assess the proposed experimental-theoretical framework, we examine a set of well-studied concentrated aqueous electrolytes with lithium salts, as well as one non-aqueous electrolyte in acetonitrile (ACN): lithium bis(trifluoromethanesulfonyl)imide (LiTFSI) in water, lithium bis(fluorosulfonyl)imide (LiFSI) in water, lithium triflate (LiOTf) in water, and LiTFSI in ACN. Here, we detail the characterization process for LiTFSI in water. 

\begin{figure}[h!]
     \centering
     \includegraphics[width=1\textwidth]{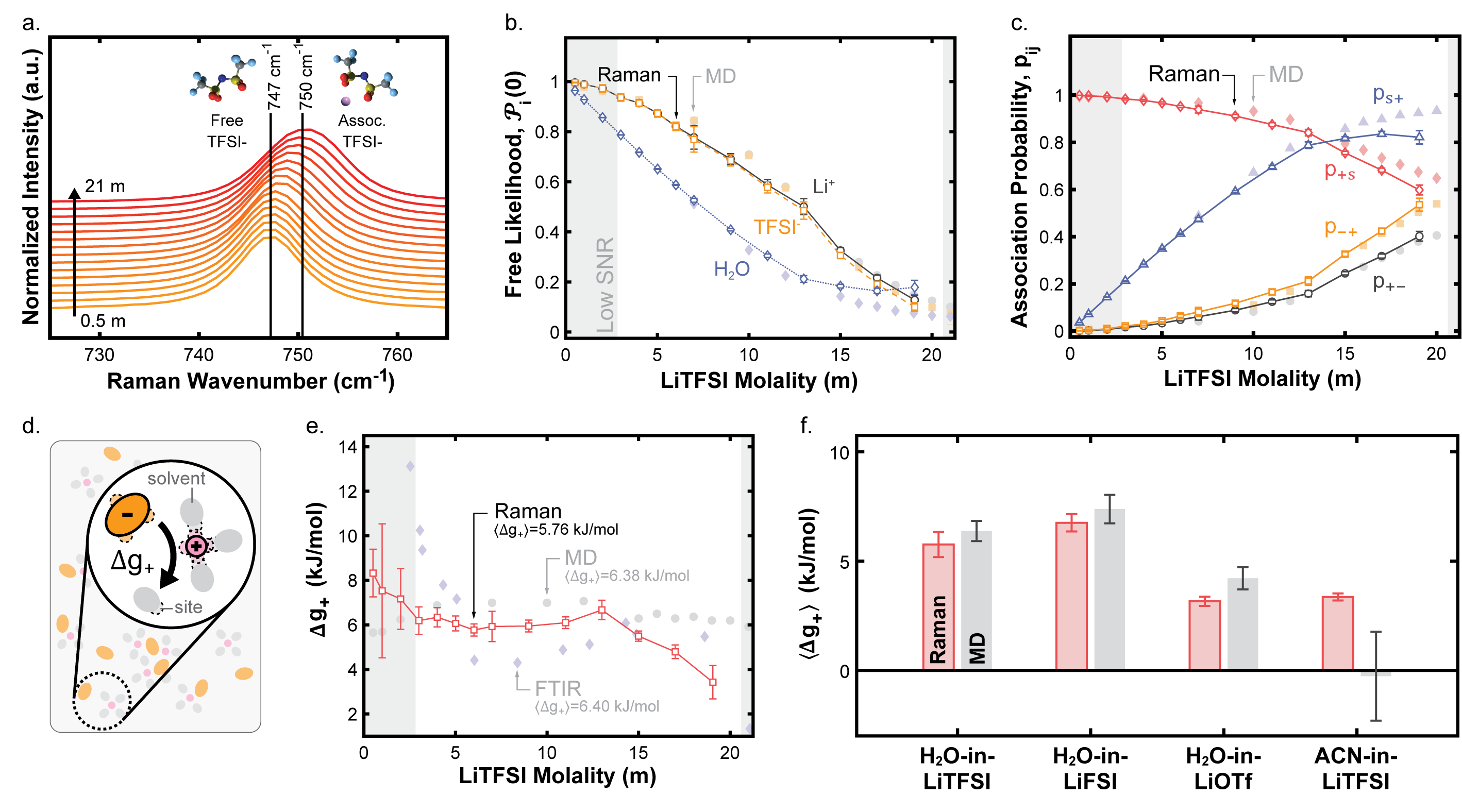} 
     \caption{\textbf{From Raman spectra to association probabilities with MFAST theory.} \textbf{a}. Raman spectra around the TFSI$^-$ S-N-S stretching mode for aqueous LiTFSI electrolytes from 0.5 m to 21 m. \textbf{b}. Free likelihood of Li$^+$, TFSI$^-$, and water vs. LiTFSI concentration, calculated using Raman peak areas, molecular functionalities, and the sticky cation approximation. Values are compared against those obtained from MD. Grey areas indicate regions where one mode has an intensity below the expected resolution window of the Raman instrument (Supplemental Discussion 3.B). \textbf{c}. Pair-wise association probabilities calculated from free likelihoods, also compared against MD. \textbf{d}. Illustration of the independent, site-specific, solvent-anion displacement reaction described by $\Delta g_+$. \textbf{e}. $\Delta g_+$ vs. concentration, calculated from association probabilities using MFAST. Raman results are compared against MD and FTIR extracted free energies. Reported free energy averages, $\left< \Delta g_+\right>$, were calculated as discussed in the Methods. \textbf{f}. $\left< \Delta g_+\right>$ calculated from Raman and MD for four different high concentration electrolytes. The parameters used in MFAST and extracted from Raman and MD are shown in Extended Data Table 1.}
     \label{fig:LiTFSI_Water_Char}
\end{figure}

Figure~\ref{fig:LiTFSI_Water_Char}a shows the concentration-dependent Raman spectrum for LiTFSI in water for the wavenumber range that is sensitive to anion-cation association. As the concentration of LiTFSI increases from 0.5 m to 21 m, we observe expected redshifts in the S-N-S stretching mode, corresponding to an increasing degree of ionic associations. Deconvoluting the peak into contributions from free TFSI$^-$ ($\sim$ 747 cm$^{-1}$) and Li-coordinated TFSI$^-$ ($\sim$ 750 cm$^{-1}$), the free likelihood of TFSI$^-$, $\mathcal{P}_-(0)$, is readily determined. The free likelihood of Li$^+$, $\mathcal{P}_+(0)$, and water, $\mathcal{P}_s(0)$, are then calculated with MFAST as shown in Figure~\ref{fig:LiTFSI_Water_Char}b. Note that in order to apply MFAST, we used the functionality of each molecule as determined previously ($f_{+}=4$, $f_{-}=3$, $f_{s}=1$), which correspond to a favored subset of Li-O associations~\cite{mceldrew2021ion}. We observe excellent agreement between Raman-determined free likelihoods and MD-calculated free likelihoods, strengthening the underlying assumptions in our analysis of the Raman spectra. Importantly, the agreement also supports the non-trivial hypothesis that free likelihoods are variables with physical significance that can be measured experimentally.

Figure~\ref{fig:LiTFSI_Water_Char}c shows the set of association probabilities calculated from the Raman-derived free likelihoods compared against MD-calculated association probabilities. The increase in $p_{+-}$ and $p_{-+}$ with the concentration of LiTFSI is consistent with an increased likelihood of ion pairing. Note that $p_{+-} \neq p_{-+}$ because the functionality of Li$^+$ ($f_{+}=4$) and TFSI$^-$ ($f_{-}=3$) are different. As expected, $p_{s+}$ also increases with concentration, meaning that with more Li$^+$ present the water is more likely to associate with Li$^+$. Conversely, $p_{+s}$ decreases with increasing LiTFSI concentration, as the Li$^+$ sites are less likely to be occupied by water and more likely to be occupied by TFSI$^-$ due to the lower ratio of water to TFSI$^-$. In Figure~\ref{fig:LiTFSI_Water_Char}c, we observe a slight disagreement with MD results at very high concentrations, which could signify the breakdown of either certain MFAST assumptions or the choice of MD simulation parameters. However, the difference is small and the overall agreement across the entire concentration range is exceptional, establishing this simple analysis of vibrational spectra as an attractive alternative to extensive MD simulations to reveal solvation structures in concentrated electrolytes.

Finally, within MFAST, the association probabilities can be related to Gibbs free energies of site associations. Since the experiments probe the degree to which water is exchanged with an anion at a Li$^+$ site, this data determines the Gibbs free energy of solvent displacement by an anion, $\Delta g_+ = \Delta g_{+-} - \Delta g_{+s}$, illustrated in Figure~\ref{fig:LiTFSI_Water_Char}d. $\Delta g_+$ quantifies the change in free energy of the sites participating in the displacement reaction. $\Delta g_+$ is powerful because it enables the representation of an entire single-solvent electrolyte structure with only a single universal thermodynamic parameter. It is then possible to write free energy functionals as a function of $\Delta g_+$, which track changes in the free energy of a specific cluster or the entire electrolyte~\cite{mceldrew2020theory, markiewitz2025ionic}. Doing so enables calculation of the expected concentration of a specific cluster, e.g. $Li^+(H_2O)_3(TFSI^-)_1$ (Supplemental Discussion 4).

Figure~\ref{fig:LiTFSI_Water_Char}e shows $\Delta g_+$ for LiTFSI in water calculated from the association probabilities. Across all concentrations, we find $\Delta g_+ > 0$, indicating that water preferentially associates with Li$^+$ over TFSI$^-$. This finding is consistent with the exceptionally high solubility of LiTFSI in water. We also observe some variation in $\Delta g_+$ over the full concentration range, but in the concentrated regime where MFAST is expected to be most accurate ($\gtrsim$ 2 m), $\Delta g_+$ shows small variations ($<$ 2 kJ/mol), indicating that it may be possible to represent the structure of a concentrated electrolyte with only a single value, $\left\langle\Delta g_+\right\rangle$. Comparing the Raman-determined $\Delta g_+$ ($\left\langle\Delta g_+\right\rangle = 5.76$ kJ/mol) to those obtained with MD ($\left\langle\Delta g_+\right\rangle = 6.38$ kJ/mol) we find good agreement, except for small differences that may originate from the slight discrepancies in association probabilities observed in \ref{fig:LiTFSI_Water_Char}c. We also apply our analysis procedure to previously reported FTIR data for the same electrolyte ($\left\langle\Delta g_+\right\rangle = 6.40$ kJ/mol)~\cite{borodin2017liquid} and again find good agreement. 

Identical analyses were conducted for Li[FSI/OTf] in water and LiTFSI in ACN (Supplemental Discussion 5), and the $\left\langle\Delta g_+\right\rangle$ for each electrolyte as determined by Raman and MD (Supplemental Discussion 6) are shown in Figure \ref{fig:LiTFSI_Water_Char}f and summarized in Extended Data Table 1. Comparing across each aqueous electrolyte, the strength of the anion-solvent displacement follows LiOTf$>$LiTFSI$>$LiFSI, which is in agreement with molecular simulations~\cite{mceldrew2021ion}. For ACN-in-LiTFSI we see a rather surprising difference in Raman- vs MD-obtained $\left<\Delta g_+\right>$. Analysis of the Raman data results in a positive $\left\langle\Delta g_+\right\rangle = 3.36$ kJ/mol and analysis of \textit{ab initio} MD data results in a negative $\left\langle\Delta g_+\right\rangle = -0.27$ kJ/mol, an inversion of association preference. Further, ACN-in-LiTFSI uniquely allows us to calculate $\Delta g_{+-}$ and $\Delta g_{+s}$ because ACN has distinct free and associated vibrational modes (Supplemental Discussion 5), which, again, show significant disagreement between Raman and MD. Deviations from experimental measurements of local structuring were previously reported for MD simulations of ACN-in-LiTFSI when using both polarizable force fields and \textit{ab initio} MD simulations~\cite{seo2012electrolyte,aaren2023global}. However, it is unclear whether MD or experiment is incorrectly probing the electrolyte structure (or both). With \textit{ab initio} MD, finite simulation times may lead to poor sampling of the coordination environment~\cite{aaren2023global}. With vibrational spectroscopy, it is possible that vibrational modes of certain ion-paired vs free anions may be indistinguishable in the spectra, as has been proposed for some TFSI$^-$ conformers~\cite{seo2012electrolyte}. To resolve this uncertainty in the following section, we further explore the ACN $\left\langle\Delta g_+\right\rangle$ disagreement by comparing MFAST-CEM property predictions from MD-obtained $\left\langle\Delta g_+\right\rangle$ with those from experiment.

\section{Concentrated Electrolytes as Cluster Composites}

\begin{figure}[h!]
     \centering
     \includegraphics[width=0.9\textwidth]{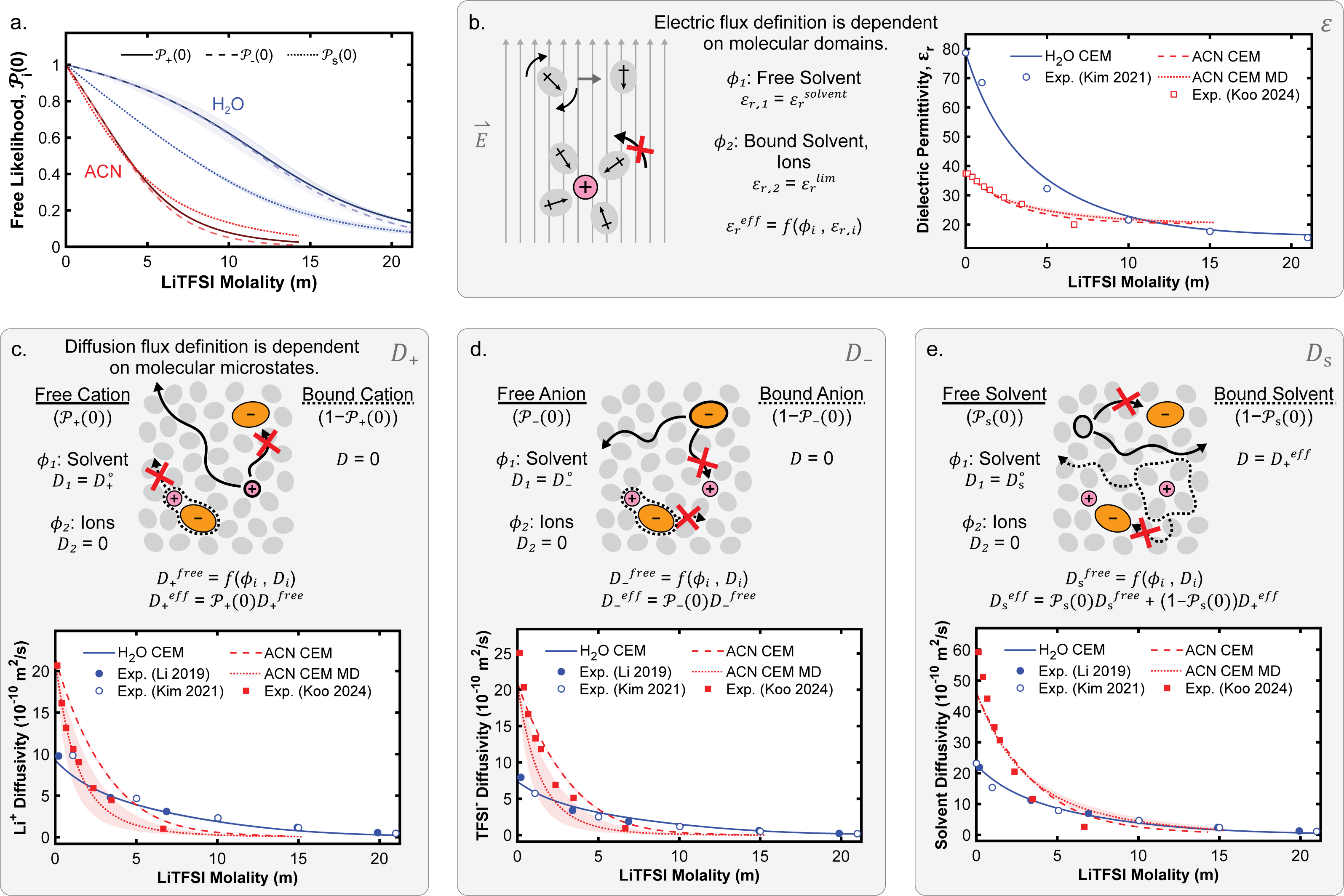}
     \caption{\textbf{Mean-field associating site thermodynamics (MFAST) with cluster effective medium (CEM) framework prediction of dielectric permittivity and molecular diffusivity for LiTFSI in water and acetonitrile (ACN).} \textbf{a}. Free likelihoods of the cation, anion, and solvent vs. salt concentration. Smooth curves are calculated from Raman-obtained $\left\langle\Delta g_+\right\rangle$. Free likelihoods are used to partition the electrolyte volume into cluster domains, whose contributions to macroscopic properties are determined by a suitable effective medium theory. \textbf{b}. Dielectric permittivity versus LiTFSI concentrations from the MFAST-CEM framework and experiment~\cite{kim2021dynamic,koo2024low}, using the Hashin-Shtrikman upper bound (HSU) for weakly polarizable, isolated cluster domains embedded in a highly polarizable, continuous free-solvent domain. \textbf{c,d,e}. Molecular diffusivities of Li$^+$, TFSI$^-$, and solvent vs. salt concentration, respectively, from the MFAST-CEM framework and experiment~\cite{li2019transport,kim2021dynamic,koo2024low}, assuming that diffusion is confined to the solvent domain. Ions (Li$^+$ and TFSI$^-$) are assumed to diffuse only as free species, while water diffuses by two modes, vehicular motion of free solvent and Li$^+$-coupled transport via hydration shells, weighted by the fraction of free ($\mathcal{P}_s(0)$) vs. associated (1-$\mathcal{P}_s(0)$) solvent, respectively. The framework applied at 25$^\circ$C in line with the experimental measurements and parameterized as shown in Extended Data Tables 1-3.}
     \label{fig:Property_Prediction}
\end{figure}

The CEM approximation treats concentrated electrolytes as multi-phase composites of single-phase cluster domains having distinct uniform properties. Here we apply the MFAST-CEM framework to predict the dielectric permittivity and molecular diffusivities of LiTFSI in water and ACN using the Hashin-Shtrikman upper bound (HSU)~\cite{hashin_variational_1962,hashin_variational_1962-1} as the effective medium theory parameterized with experimental data~\cite{Compan_PRE,Compan_PRL}. In these examples, the HSU bound, which is attained by space-filling core-shell sphere packings~\cite{torquato2002random}, captures dominant contributions from a continuous phase (free solvent for permittivity or free ions for diffusivity) with weaker contributions from other, mostly isolated phases (larger ion-solvent clusters in both cases). Predictions of $\left<\Delta g_+\right>$ from Raman spectra and MD simulations are compared with experimental measurements in Figure~\ref{fig:Property_Prediction}~\cite{li2019transport,kim2021dynamic,koo2024low}. The free likelihoods, $\mathcal{P}_i(0)$, which determine the equilibrium distribution of molecular clusters for LiTFSI in water/ACN, are calculated from the respective $\left<\Delta g_+\right>$ (Figure~\ref{fig:Property_Prediction}a). Using the averaged displacement free energy provides smooth property curves that are easier to analyze and yield predictions very similar to those obtained from discrete measurements of $\mathcal{P}_i(0)$ (Supplemental Figures 6,9,10).

To predict macroscopic properties using CEM theory, we must first determine the relevant flux modes and the volume fractions of different cluster domains. For example, the dielectric permittivity, which describes macroscopic polarization in response to an electric field, is approximated with independent contributions from free species and ion-solvent clusters occupying volume fractions, $\phi_i$. As illustrated in Figure \ref{fig:Property_Prediction}b, we assume the free-solvent phase has the same permittivity as the pure bulk solvent ($\varepsilon_r^{solvent}$), while cluster-bound solvent molecules and ions have restricted orientational polarization leading to reduced permittivity, which can be estimated from a single experimental measurement in the high concentration limit ($\varepsilon_r^{lim}$) (Methods and Extended Data Table 2). Analogous approximations are made in circuit models of Dielectric Relaxation Spectroscopy (DRS) with independent contributions from free solvent, bound solvent, and ion pairs~\cite{Hefter2020DRS}. As shown in Figure~\ref{fig:Property_Prediction}b, the MFAST-CEM framework accurately predicts how the experimentally measured dielectric constant decays with increasing molality of LiTFSI in both water and ACN, as a result of the reduction in free solvent. Additional contributions from ion-pairs and induced dipole moments, which are important in low-dielectric solvents~\cite{Self2018interplay}, are clearly negligible. Notably, the predictions of $\varepsilon_r$ appear to be rather invariant to $\left<\Delta g_+\right>$, as indicated by the small difference in predicted $\varepsilon_r$ for LiTFSI in ACN using $\left<\Delta g_+\right>$ obtained from Raman vs MD.

Next we apply the MFAST-CEM framework to predict the molecular diffusivities of ions and solvents versus salt concentration. Since a given species can belong to various cluster domains with different diffusion rates, one must take an ensemble average over these microstates to obtain the effective diffusivity, $\mathcal{D}^{eff}_{i} = \langle \bar{D}_i\rangle = \sum_{j\in\Omega}\mathcal{P}_i(j)\bar{D}_{i|j}$, where $\mathcal{P}_i(j)$ is the probability for species $i$ to be in its $j^{th}$ microstate and $\bar{D}_{i|j}$ is the characteristic diffusivity of species $i$ in its $j^{th}$ microstate. For example, a fully solvated cation may diffuse by vehicular transport, whereas the same cation in an anion pair may exhibit structural diffusion, i.e. hopping between bound states. For simplicity, here we account for the vehicular transport of the free species and assume that ion-paired species are immobile (Methods). We further assume that cation-associated solvents move with the cation at the same effective diffusivity. These assumptions are illustrated in Figure~\ref{fig:Property_Prediction}c-e. Additional diffusion mechanisms can be incorporated in more general formulations of CEM theory~\cite{Compan_PRE,Compan_PRL}. To test these assumptions, we measure the molecular diffusivities of Li$^+$, TFSI$^-$, and water/ACN at 0.1 m ($D_i^\circ$) using PFG-NMR (Methods and Extended Data Table 3) and use the MFAST-CEM framework to predict how the diffusivities vary with concentration, as shown in Figure~\ref{fig:Property_Prediction}c-e. The good agreement with experimental data shows that the decaying profiles arise from the increasing ionic associations, as well as the increase in the volume fraction of salt leading to larger immobile regions, both of which inhibit diffusivity. Small observed deviations could be attributable to neglected  higher-order effects, such as the motion of ionic clusters or other coupled fluxes (especially in ACN), as well as uncertainties in $\left<\Delta g_+\right>$ values obtained from both Raman spectra and MD.

Overall, we find that the MFAST-CEM framework is able to quantitatively predict and explain the concentration dependence of dielectric permittivity and molecular diffusivities in SiSEs. For Water/ACN-in-LiTFSI, the total set of predictions displays a maximum mean absolute percentage error (MAPE) of 44\% with an average MAPE of 27\% and Pearson's $r$ $>0.96$ (Supplemental Tables 1-2). Equivalent analyses were conducted for the dielectric permittivity and molecular diffusivities of Water-in-Li[FSI/OTf] (Supplemental Figures 7-8 and Supplemental Tables 1-2). Moreover, MFAST parameterization using vibrational spectroscopy is much easier and faster than with MD simulations and results in CEM predictions of comparable or better accuracy.

\section{Concentrated Electrolytes as Effective Dilute Solutions}

\begin{figure}[h!]
     \centering
     \includegraphics[width=1\textwidth]{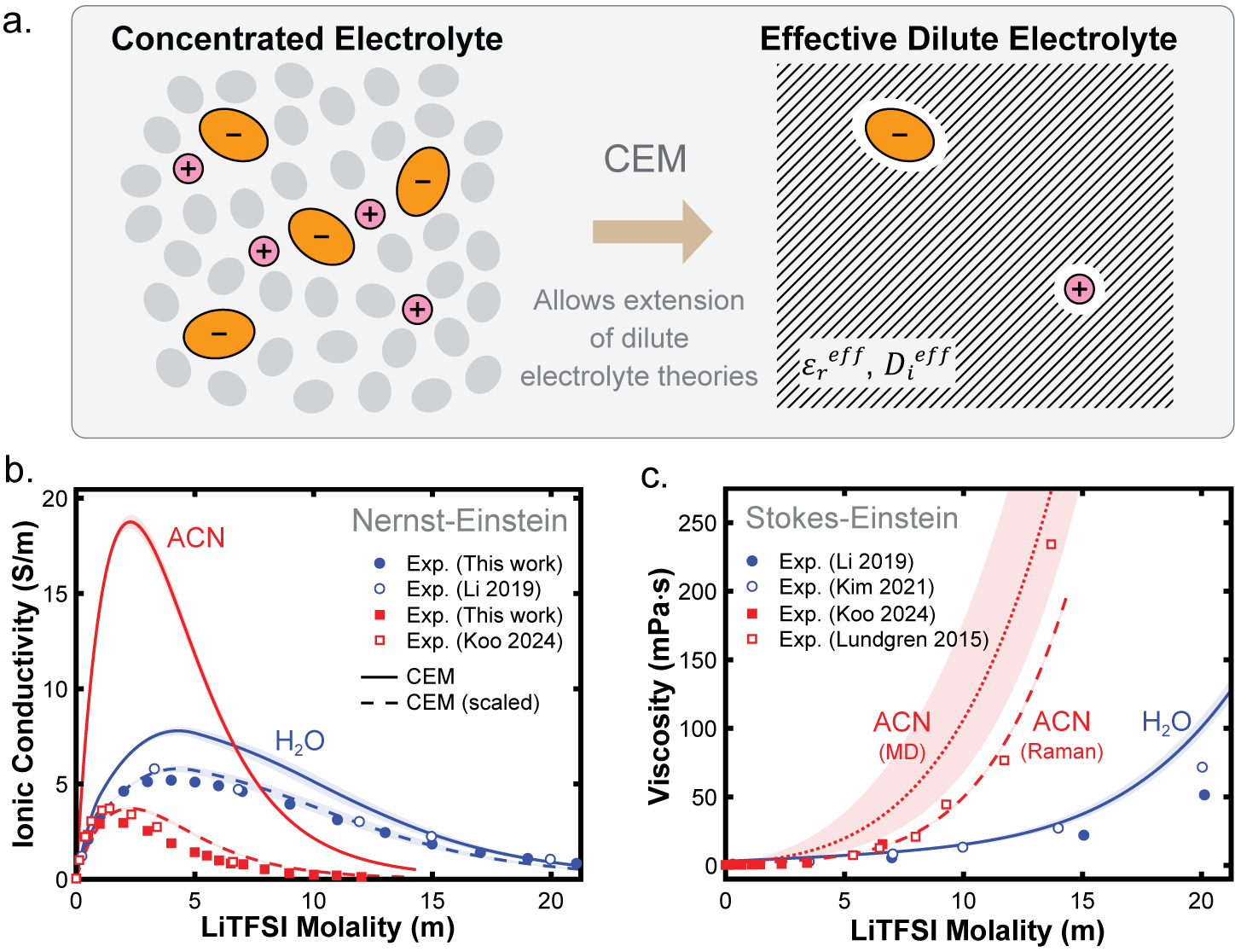}
     \caption{\textbf{Concentrated electrolytes as effective dilute solutions.} \textbf{a}. Schematic of the dilute-solution CEM approximation. \textbf{b}. Ionic conductivity vs. LiTFSI concentration in Water/ACN from the extension of Nernst-Einstein theory to the effective dilute electrolyte representation of LiTFSI compared against experimental measurements~\cite{li2019transport,koo2024low}, shown with and without an empirical scaling factor (inverse Haven ratio). \textbf{c}. Viscosity vs. LiTFSI concentration in Water/ACN from the extension of Stokes-Einstein theory to the effective dilute electrolyte representation of LiTFSI compared against experimental measurements~\cite{li2019transport,kim2021dynamic,koo2024low,lundgren2015characterization}. The MFAST-CEM framework applied at 25$^\circ$C in line with the experimental measurements and parameterized as shown in Extended Data Table 1 and 3.}
     \label{fig:CEM_Ext}
\end{figure}

To predict additional collective properties, such as ionic conductivity and viscosity, we propose modeling concentrated electrolytes as dilute solutions of ions in homogeneous, effective solvents described by the MFAST-CEM framework, as shown in Figure~\ref{fig:CEM_Ext}a and compared with experimental data for Water/ACN-in-LiTFSI ~\cite{li2019transport,kim2021dynamic,koo2024low} in Figure~\ref{fig:CEM_Ext}b-c. A similar hypothesis was first made to explain underscreening in ionic liquids~\cite{gebbie2013ionic,gebbie2015long,gebbie2017long,lee2015room,smith2016electrostatic}, but here we provide a molecular theory of the effective medium approximation for specific ions and solvents.

Consistent with the effective dilute-solution approximation, we first use the Nernst-Einstein equation to relate the MFAST-CEM framework-predicted ionic diffusivities to ionic conductivity in Water/ACN-in-LiTFSI (Methods). We also measure the ionic conductivities in these electrolytes, which are consistent with reported values, and find good agreement with the theoretically predicted concentration dependence, although experimental values are smaller by a constant factor (especially for ACN), as shown in Figure~\ref{fig:CEM_Ext}b~\cite{li2019transport,koo2024low}. This deviation is expected since the Nernst-Einstein equation neglects ion-ion correlations, which often leads to over-prediction of ionic conductivity~\cite{nilsson2020interactions,pothmann2024overdetermination,bergstrom2024ion}. Nevertheless, the approach can achieve exceptional fits of the data by scaling with concentration-independent inverse Haven ratios of 0.77 and 0.34 for Water- and ACN-in-LiTFSI, respectively, consistent with literature values~\cite{popov2020critical}. The resulting maximum MAPE is 50\% with an average MAPE of 31\% and Pearson correlation coefficients $>0.87$ (Supplemental Table 3).

As another example of the dilute-solution approximation, we predict the viscosity of concentrated electrolytes from the MFAST-CEM ionic diffusivities using the Stokes-Einstein relation. This approach assumes Brownian motion of an isolated spherical particle in a continuous viscous fluid, whose radius and hydrodynamic boundary condition are chosen to fit experimental data~\cite{edward1970molecular,pau1990application,hansen2006theory}. For super-concentrated electrolytes, it has been observed that cations seem to obey the no-slip boundary condition, while anions show signs of hydrodynamic slip~\cite{Bockris1998,ishii2015transport}. Here, we apply the Stokes-Einstein relation to predict the viscosity of Water- and ACN-in-TFSI using the cation's ionic radius and the MFAST-CEM framework-predicted diffusivity, assuming no slip (Methods), and find good agreement with experimental data ~\cite{li2019transport,kim2021dynamic,koo2024low,lundgren2015characterization}, as shown in Figure~\ref{fig:CEM_Ext}c. For high concentrations $\geq 7$ m, the maximum MAPE is 54\% with an average MAPE of 37\% and Pearson correlation coefficients $>0.95$ (Supplemental Table 4) Interestingly, we observe that using $\left<\Delta g_+\right>$ from MD simulations leads to a significant over-prediction of viscosity, whereas predictions from Raman spectra are in much better agreement with experiment. Applying the Stokes-Einstein relation with the MFAST-CEM framework-predicted anion diffusivity and slip boundary conditions predicts the viscosity with similar accuracy (Supplemental Figure 11), showing the consistency of the dilute-solution approximation.

\section{Conclusion}
We establish the possibility of mapping experimentally measured molecular vibrations to macroscopic properties of concentrated electrolytes, modeled as effective ion-solvent cluster composites. Molecular association probabilities inferred from changes in molecular vibrations are in excellent agreement with those obtained from MD simulations, showing their consistency. We use MFAST theory to characterize the Gibbs free energy of site association with a universal thermodynamic parameter and then predict the concentration dependence of dielectric permittivity, molecular diffusivities, and other effective properties using CEM theory directly from vibrational spectra. Moreover, we show that dilute-solution approximations, such as the Nernst-Einstein and Stokes-Einstein relations, can accurately predict properties of concentrated solutions, such as ionic conductivity and solution viscosity, respectively, using MFAST-CEM predictions of effective properties up to very high salt concentrations. 

Future work could explore, for example, how the predicted permittivity is related to solvation energies and ionic activities in concentrated electrolytes. While we have focused on single-salt, single-solvent electrolytes, the MFAST-CEM framework is easily extended to multi-component electrolytes, as long as pairwise associations persist with consistent molecular functionalities. MFAST theory could also be extended for complex shape-changing molecules, such as glymes, which chelate the cation. A challenge in some cases could be the deconvolution of spectra with significantly overlapping vibrational modes, which could be addressed using additional input from MD simulations. The main advantage of our framework, however, is its physically transparent mathematical structure.

\section{Acknowledgements}
We are grateful to Gustavo M. Hobold and Yash Samantaray for helpful discussions. D.M.M. and M.Z.B. acknowledge support from the Center for Enhanced Nanofluidic Transport 2 (CENT$^{2}$), an Energy Frontier Research Center funded by the U.S. Department of Energy (DOE), Office of Science, Basic Energy Sciences (BES), under award \# DE-SC0019112. D.M.M. also acknowledges support from the National Science Foundation Graduate Research Fellowship under Grant No. 2141064. D.A.S. and B.M.G acknowledge support from the National Science Foundation under award number 2045868. 

\section{Author Contributions}
D.M.M conceived the idea of the project which was formalized with D.A.S and refined with B.M.G and M.Z.B. D.A.S designed the experimental framework, prepared the materials, and performed the Raman spectroscopy, NMR, and electrochemical experiments assisted by D.M.M and B.M.G. D.M.M developed the theoretical framework discussed with D.A.S and M.Z.B. D.A.S carried out the NMR analysis. D.M.M and D.A.S conducted the Raman analysis. B.M.G and M.Z.B supervised the project. All the authors discussed the results, analyzed the data, and prepared the manuscript.

\section{Corresponding Authors}
Correspondence to Martin Z. Bazant or Betar M. Gallant.

\section{Competing Interests}
The authors declare no competing interests.

\newpage

\renewcommand{\figurename}{Figure}
\renewcommand{\theequation}{M\arabic{equation}} 
\renewcommand{\thefigure}{M\arabic{figure}} 
\renewcommand{\thetable}{M\arabic{table}}  

\setcounter{equation}{0}
\setcounter{figure}{0}
\setcounter{table}{0}
\setcounter{section}{0}

\begin{center}
    \section*{Methods}
\end{center}

\section{Electrolyte Preparation}
Lithium bis(trifluoromethylsulfonyl)imide (LiTFSI, 99.99\%, Sigma-Aldrich, vacuum-dried at 100 $^\circ$C), lithium bis(fluorosulfonyl)imide (Foranext\textsuperscript{\textregistered} LiFSI, 99.99\%, Arkema, vacuum-dried at 75 $^\circ$C), and lithium trifluoromethanesulfonate (LiOTf, 99.995\%, Sigma-Aldrich, vacuum-dried at 100 $^\circ$C) were vacuum-dried overnight in a Buchi glass oven, and stored under Argon. Electrolytes were prepared by weighing out anhydrous salts in an Argon filled glovebox (H$_2$O content $<$ 0.1 ppm, O$_2$ content $<$ 0.1 ppm, MBRAUN). For aqueous electrolytes, Milli-Q water was added outside the glovebox, and the samples were diluted until the correct concentration was achieved. Acetonitrile (99.9\%, anhydrous, Sigma-Aldrich) electrolytes were prepared and sampled inside the glovebox.

\section{Vibrational Spectroscopy}
Electrolyte samples were sealed in glass NMR tubes. Raman spectroscopy was performed at room temperature using a Renishaw inVia Confocal Raman Microscope. Unless stated otherwise, a 785nm 50mW laser was used with a 1200 lines/mm reflectance grating. A 532nm 50mW laser with a 2400 lines/mm reflectance grating was used only in the case that the Raman scattering signal was too weak compared to the baseline for the 785nm laser. 40 accumulations were collected per sample to improve the signal-to-noise ratio of the spectra. Raman spectra were baseline corrected with the IAsLS algorithm~\cite{he2014baseline}, and then fit with pseudo-Voigt peaks using non-linear least squares fitting. Peak widths, peak locations, and psuedo-Voigt shape factors of each peak were kept the same for all concentrations, only the peak area varies versus concentration. For the case of the free anions, dilute electrolyte spectra were used to determine peak location, peak width, and pseudo-Voight shape factor of the peak corresponding to free anions. 

\section{PFG-NMR}
PFG-NMR spectroscopy was used to investigate molecular diffusivities in dilute electrolytes. Electrolyte samples were prepared with 0.1 m Li salt in water/ACN. \textsuperscript{1}H, \textsuperscript{7}Li, and \textsuperscript{19}F NMR experiments were conducted in a 500.34 MHz Bruker Avance Neo spectrometer equipped with a 5 mm nitrogen-cooled Prodigy BBO cryoprobe. PFG-NMR experiments were conducted using the ledbpgp2s pulse sequence. The diffusion and gradient durations were tuned such that the relevant peak intensity dropped 10–20x from the weakest to strongest gradient strength. Diffusion data was processed using the MestReNova software.

\section{Other Characterization}
Ionic conductivities were measured using a benchtop conductivity probe (Oakton CON 700) equipped with a 2-cell conductivity electrode. Before each use, the probe was calibrated in three different ranges with KCl standards of 1413 $\mu$S/cm, 12.88 mS/cm, 111.8 mS/cm at 25 $^\circ$C.

\section{Mean-Field Associating Site Thermodynamics}
The Mean-Field Associating Site Thermodynamics (MFAST) theory is leveraged to extract the association probabilities and the Gibbs free energy of association from the deconvolution of the vibrational spectra. This theory utilizes the conservation of these short-range associations and establishes an equilibrium distribution on the site occupation through mass action laws (Supplemental Discussion 1)~\cite{Compan_PRL,Compan_PRE}. From vibrational spectroscopy and deconvoluting the spectra one can obtain the distribution of local cluster. From these local cluster distributions and applying MFAST the association probabilities and thus the Gibbs free energy of associations can be calculated. Employing MFAST provides one way to use Cluster Effective Medium (CEM) theory for macroscopic predictions~\cite{Compan_PRL,Compan_PRE} and predictions around the structure of the cluster networks observed in concentrated electrolytes by using the “Theory of ion aggregation and gelation in super-concentrated electrolytes" developed by McEldrew \textit{et al.} (Supplemental Discussion 4)~\cite{mceldrew2020theory}.

\section{Extracting the Gibbs Free Energy of Association from Vibrational Spectroscopy}

Through vibrational spectroscopy, we are able to identify the equilibrium distribution of local solvation environments. For the solutions considered here, the anion's and the ACN solvent's environments were able to be extracted with Raman spectroscopy. These states without ionic associations are classified as free and their likelihood of the species being in said microstate is denoted by $\mathcal{P}_i(0)$. Using MFAST with experimental measurements, the fraction of free/SSIP anions can be written as,
\begin{equation}
    \hat{\mathcal{P}}_-(0)=\left(1-p_{-+}\right)^{f_-}
\end{equation}

\noindent and for the fraction of free ACN, 
\begin{equation}
    \hat{\mathcal{P}}_s(0)=\left(1-p_{s+}\right)^{f_s}
\end{equation}

\noindent where $f_i$ represents the number of associations the species can undergo and $p_{ij}$ is the $ij$ association probabilities, i.e. the likelihood of species $i$ to be found associated with species $j$. By experimentally determining the association probabilities, one can use MFAST to determine the Gibbs free energy of site association. The exact derivation for the Gibbs free energy of site associations from these experimental observation are shown in the SI (Supplemental Discussion 5). The average Gibbs free energy of site association was calculated within the resolution window for our Raman measurements and literature FTIR deconvolutions~\cite{borodin2017liquid}; specifically, using an uncertainty weighted average for our measurements and an arithmetic average for the FTIR measurements as its uncertainty was not reported. Additionally, the average Gibbs free energy of site association for the molecular dynamics simulations was calculated by an arithmetic average across all concentrations~\cite{mceldrew2021ion,aaren2023global}. The general method for extracting the Gibbs free energy of site association from MD simulations has been analogously detailed in Ref.~\cite{mceldrew2021ion} and is also briefly described for the MD simulations from literature in the SI (Supplemental Discussion 6).

\section{Cluster Effective Medium}
The macroscopic property predictions (shown in Figure 3.b-e) were obtained by applying Cluster Effective Medium (CEM) theory with MFAST (Supplemental Discussion 2). Rigorously formalized by Markiewitz \textit{et al.}, CEM theory extends classical continuum models of composite materials to the molecular level~\cite{Compan_PRL,Compan_PRE}. This perspective is built on the basis that individual molecular environments, i.e. a cluster displays a characteristic “pure phase” physical property. Therefore by accounting for these “pure phase” physical property and how the clusters are distributed in the solution, one can average over these unique domains to calculated the effective properties of the medium. These characteristic “pure phase” properties are currently parameterized by experiments. This CEM theory incorporates both microscopic and macroscopic physics to capture macroscopic properties. The CEM theory is constructed to allow for varying degrees of resolution by accounting for unique cluster contributions. Historically similar perspectives have found great utility. For example, adjacent theories such as those based on cluster expansion methods and statistical associating fluid theory have found similar success in capturing macroscopic properties with varying degrees of parameterization~\cite{kirkwood1951statistical,bernard1992conductance,blum1995general,dufreche2005analytical,hansen2006theory,held2014epc,gering2017prediction}. CEM in its MFAST-CEM framework has been shown to quantitatively predict the dielectric permittivity and diffusivity in concentrated electrolytes using MD data for MFAST~\cite{Compan_PRL,Compan_PRE}; however from CEM's formulation, it is believed to work for other macroscopic properties such as electrical and thermal conductivity.

\subsection{Dielectric Permittivity}
The dielectric permittivity of a solution reflects how well the medium is able to polarize in response to an electric field. The dielectric permittivity is an essential property in electrolyte design and has been shown to be captured by the CEM theory in Ref.~\cite{Compan_PRL,Compan_PRE}. To capture the dielectric permittivity with the CEM theory we focus on two regions, (1) a highly polarizable region of free solvent molecules and (2) a weakly polarizable region of associated species. Given these concentrated electrolytes considered have connected highly polarizable regions and are isotropic, the Hashin-Shtrikman upper bound approach~\cite{hashin_variational_1962,hashin_variational_1962-1} is a reasonable choice as rigorously shown in Ref.~\cite{Compan_PRL,Compan_PRE}:
\begin{equation}
    \label{V_DE}
    \epsilon_r^{eff} = \left(\frac{\phi_{s|free}}{3\varepsilon_r^{solvent}}+\frac{1-\phi_{s|free}}{2\varepsilon_r^{solvent}+\varepsilon_r^{lim}}\right)^{-1}-2\varepsilon_r^{solvent}
\end{equation}

\noindent where $\epsilon_r^{eff}$ is the predicted effective dielectric permittivity of the solution, $\varepsilon_r^{solvent}$ is the dielectric permittivity of the neat solvent, $\varepsilon_r^{lim}$ is the limiting dielectric permittivity measured in the super-concentrated regime, and $\phi_{s|free}$ is the volume fraction of free solvent. In the supplemental information (SI), MFAST-CEM predictions are shown using the Hashin-Shtrikman upper bound approach for all the concentrated solutions studied in this work (Figure 3.b and Supplemental Figure 7).

\subsection{Diffusivity}
A critical property in electrolyte design is the molecular diffusivity that quantifies the ability of species to migrate through the solution. Following CEM theory, the different microstate diffusivities must be weighted by the fraction of the species in said microstate. 

\begin{equation}
    \label{D_eff}
    \mathcal{D}^{eff}_i = \langle\bar{D}_i \rangle = \sum_{j\in\{\theta_k\}} \bar{D}_{i|j}\mathcal{P}_i(j)
\end{equation}

\noindent where $\mathcal{D}^{eff}_i$ is the predicted measurable diffusivity, $\bar{D}_{i|j}=f_{i|j}\left(\{\phi_k\},\{D_{k}\}\right)$ is the effective diffusivity of species $i$ in its $j^{th}$ microstate, and $\mathcal{P}_i(j)$ is the likelihood of species $i$ to be in its $j^{th}$ microstate. In this work, the microstate is classified by the number of ionic associations present. The likelihood of a microstate can be calculated using MFAST generating the MFAST-CEM framework (Supplemental Discussion 1).

For simplicity, we focus only on the free ions vehicular motion but the general formulation to incorporate mobile clusters and structural effects is shown in the rigorous formulation~\cite{Compan_PRL,Compan_PRE}. This simplification means that $\bar{D}_{i|1}$ will be set to zero for all cases, except those with significant coupled fluxes. In short for concentrated electrolytes, the cation motion is strong enough to drag solvent molecules with it, meaning $\bar{D}_{s|1}$ is non-zero and will be equal to $\mathcal{D}^{eff}_+$.

To determine the effective free species diffusivity, we consider two regions, (1) a highly mobile region of solvent and (2) an immobile region of ionic species. For the concentrated electrolytes considered here, they are expected be isotropic and have connected highly mobile regions meaning that the Hashin-Shtrikman upper bound approach is a reasonable choice as rigorously shown in Ref.~\cite{Compan_PRL,Compan_PRE}:
\begin{equation}
    \label{V_Diff}
    \bar{D}_{i|0} = D_i^\circ\frac{2\phi_s}{3-\phi_s}
\end{equation}

\noindent where $\bar{D}_{i|0}$ is the effective vehicular diffusivity of free species $i$, $D_i^\circ$ is the dilute molecular diffusivity of species $i$ measured experimentally, and $\phi_s$ is the volume fraction of solvent. In the SI, MFAST-CEM predictions using the Hashin-Shtrikman upper bound approach for all concentrated solutions studied in this work are shown (Figure 3.c-e and Supplemental Figure 8).

\section{Ionic Conductivity}
Another critical property in electrolyte design is ionic conductivity that dictates the ability of the medium to transport ions. Here, we evaluate the Nernst-Einstein relationship using the molecular diffusivities calculated from the MFAST-CEM framework: 
\begin{equation}
    \label{Ionic conductance}
    \sigma = \frac{F^2}{RT}c_{salt}\left(\mathcal{D}^{eff}_++\mathcal{D}^{eff}_-\right)
\end{equation}

\noindent where $F$ is the Faraday constant, $R$ is the gas constant, $T$ is the temperature in kelvin, and $c_{salt}=c_+=c_-$ is the salt concentration. Our proposed application of the Nernst-Einstein relationship using the molecular diffusivities appears to produce semi-quantitative results. Additionally as the maximum conductivity differs largely from the experimental maximum conductivity, the predictions are scaled to the maximum experimental conductivity to naively account for the deviations. Converting from molality to molarity for ionic conductivity predictions was done through interpolation from our collected molality-molarity values for ACN-in-LiTFSI and literature values for Water-in-LiTFSI~\cite{degoulange2021toward}.

\section{Viscosity}
Viscosity is an important property for electrolyte design as it underpins many other critical properties, manufacturing, and battery operations. We propose using the Stokes-Einstein relationship with stick boundary conditions to predict the viscosity from the alkali cation's CEM predicted properties:
\begin{equation}
    \label{SER_Stick}
    \eta=\frac{k_BT}{6\pi r_+\mathcal{D}^{eff}_+}
\end{equation}

\noindent where $r_+$ is the crystal radius of the cation. Our proposed application of the Stokes-Einstein relationship yields semi-quantitative results.

\newpage

\renewcommand{\figurename}{Figure}
\renewcommand{\theequation}{E\arabic{equation}} 
\renewcommand{\thefigure}{E\arabic{figure}} 
\renewcommand{\thetable}{E\arabic{table}}  

\setcounter{equation}{0}
\setcounter{figure}{0}
\setcounter{table}{0}
\setcounter{section}{0}

\begin{center}
    \section*{Extended Data}
\end{center}

\begin{table}[h!]
\caption{\raggedright\textbf{Mean-Field Associating Site Thermodynamics (MFAST) parameterization}}
\label{tab:MFAST_Param}
\begin{tabular}{c|cc|c|c|}
\cline{2-5}
 & \multicolumn{1}{c|}{$f_i$} & $r_i$ (\AA) & $\Delta g_{+}$ (kJ/mol) & MD $\Delta g_{+}$ (kJ/mol) \\ \hline
\multicolumn{1}{|c|}{\textbf{Water-in-LiTFSI}} & \multicolumn{2}{c|}{} & 5.761 & 6.376$^a$ \\ \hline
\multicolumn{1}{|c|}{Li$^+$} & \multicolumn{1}{c|}{4$^a$} & 0.760  &  & \\ \cline{1-3}
\multicolumn{1}{|c|}{TFSI$^-$} & \multicolumn{1}{c|}{3$^a$} & 3.387  &  & \\ \cline{1-3}
\multicolumn{1}{|c|}{Water} & \multicolumn{1}{c|}{1$^a$} & 1.689  &  & \\ \hline
\multicolumn{1}{|c|}{\textbf{Water-in-LiFSI}} & \multicolumn{2}{c|}{} & 6.757 & 7.378$^a$ \\ \hline
\multicolumn{1}{|c|}{Li$^+$} & \multicolumn{1}{c|}{4$^a$} & 0.760  & & \\ \cline{1-3}
\multicolumn{1}{|c|}{FSI$^-$} & \multicolumn{1}{c|}{3$^a$} & 2.892  &  & \\ \cline{1-3}
\multicolumn{1}{|c|}{Water} & \multicolumn{1}{c|}{1$^a$} & 1.689  & & \\ \hline
\multicolumn{1}{|c|}{\textbf{Water-in-LiOTf}} & \multicolumn{2}{c|}{} & 3.160 & 4.211$^a$ \\ \hline
\multicolumn{1}{|c|}{Li$^+$} & \multicolumn{1}{c|}{4$^a$} & 0.760  & & \\ \cline{1-3}
\multicolumn{1}{|c|}{OTf$^-$} & \multicolumn{1}{c|}{3$^a$} & 2.739  & & \\ \cline{1-3}
\multicolumn{1}{|c|}{Water} & \multicolumn{1}{c|}{1$^a$} & 1.689 & & \\ \hline
\multicolumn{1}{|c|}{\textbf{ACN-in-LiTFSI}} & \multicolumn{2}{c|}{} & 3.358 & -0.268$^b$ \\ \hline
\multicolumn{1}{|c|}{Li$^+$} & \multicolumn{1}{c|}{4} & 0.760  & & \\ \cline{1-3}
\multicolumn{1}{|c|}{TFSI$^-$} & \multicolumn{1}{c|}{3} & 3.387 & & \\ \cline{1-3}
\multicolumn{1}{|c|}{ACN} & \multicolumn{1}{c|}{1} & 2.286 & & \\ \hline
\end{tabular}
\\[10pt]\raggedright
These values were recorded at 25$^\circ$C except for the $\Delta g_{+}$ values from MD simulations, which were calculated at 300 K for the Water and 293 K for the ACN. $^a$ Values reported in or calculated from Ref.~\cite{mceldrew2021ion}. $^b$ Values calculated from Ref.~\cite{aaren2023global}. Radii calculated from MoloVol~\cite{maglic2022molovol}, except for Li$^+$ which is the ionic radius.
\end{table}

\begin{table}[h!]
\caption{\raggedright\textbf{Dielectric permittivity parameterization for the mean-field associating site thermodynamics with cluster effective medium framework's predictions}}
\label{tab:Die_Param}
\begin{tabular}{c|c|c|}
\cline{2-3}
 & $\varepsilon_r^{solvent}$ & $\varepsilon_r^{lim}$ \\ \hline
\multicolumn{1}{|c|}{\textbf{Water-in-LiTFSI}} & 78.61~\cite{kim2021dynamic} & 15.54~\cite{kim2021dynamic} \\ \hline
\multicolumn{1}{|c|}{\textbf{Water-in-LiFSI}} & 78.61$^a$ & 15.54$^a$ \\ \hline
\multicolumn{1}{|c|}{\textbf{Water-in-LiOTf}} & 78.96~\cite{asaki2002dielectric} & 5.48 (Fitted)~\cite{asaki2002dielectric} \\ \hline
\multicolumn{1}{|c|}{\textbf{ACN-in-LiTFSI}} & 38~\cite{koo2024low} & 20~\cite{koo2024low} \\ \hline
\end{tabular}
\\[10pt]\raggedright
$^a$ Synthetic value mirroring values from experimental measurements for Water-in-LiTFSI~\cite{kim2021dynamic}. These values were recorded at 25$^\circ$C except for the Water-in-LiOTf measurements, which were recorded at room temperature.
\end{table}

\begin{table}[h!]
\caption{\raggedright\textbf{Diffusivity parameterization for the mean-field associating site thermodynamics with cluster effective medium framework's predictions}}
\label{tab:Diff_Param}
\begin{tabular}{c|c|}
\cline{2-2}
 & $D_i^\circ$ (m$^2$/s) \\ \hline
\multicolumn{1}{|c|}{\textbf{Water-in-LiTFSI}} & \\ \hline
\multicolumn{1}{|c|}{Li$^+$} & 9.27$\times10^{-10}$ \\ \hline
\multicolumn{1}{|c|}{TFSI$^-$} & 7.37$\times10^{-10}$ \\ \hline
\multicolumn{1}{|c|}{Water} & 22.7$\times10^{-10}$ \\ \hline
\multicolumn{1}{|c|}{\textbf{Water-in-LiFSI}} &  \\ \hline
\multicolumn{1}{|c|}{Li$^+$} & 10.2$\times10^{-10}$ \\ \hline
\multicolumn{1}{|c|}{FSI$^-$}  & 10.7$\times10^{-10}$ \\ \hline
\multicolumn{1}{|c|}{Water} & 27.1$\times10^{-10}$ \\ \hline
\multicolumn{1}{|c|}{\textbf{Water-in-LiOTf}} & \\ \hline
\multicolumn{1}{|c|}{Li$^+$} & 9.88$\times10^{-10}$ \\ \hline
\multicolumn{1}{|c|}{OTf$^-$} & 9.55$\times10^{-10}$ \\ \hline
\multicolumn{1}{|c|}{Water} & 24.3$\times10^{-10}$ \\ \hline
\multicolumn{1}{|c|}{\textbf{ACN-in-LiTFSI}} & \\ \hline
\multicolumn{1}{|c|}{Li$^+$} & 21.6$\times10^{-10}$ \\ \hline
\multicolumn{1}{|c|}{TFSI$^-$} & 21.0$\times10^{-10}$ \\ \hline
\multicolumn{1}{|c|}{ACN} & 46.1$\times10^{-10}$ \\ \hline
\end{tabular}
\\[10pt]\raggedright
These values were recorded at 25$^\circ$C at 0.1 m.
\end{table}

\clearpage

\newpage

\renewcommand{\figurename}{Figure}
\renewcommand{\theequation}{S\arabic{equation}} 
\renewcommand{\thefigure}{S\arabic{figure}} 
\renewcommand{\thetable}{S\arabic{table}}  

\setcounter{equation}{0}
\setcounter{figure}{0}
\setcounter{table}{0}
\setcounter{section}{0}

\begin{center}
    \section*{Supplemental Information}
\end{center}

\section{Mean-Field Associating Site Thermodynamics}~\label{ST_SRA_Sec}
The theory of mean-field associating site thermodynamics (MFAST) focuses on how pair-wise associations can create a rich set of microscopic environments. In the dilute regime, these short-range associations are relatively unchanging, and long range electrostatics governs the solution structure. However in concentrated solutions, short-range associations can predominate changes in equilibrium solvation, thereby capturing these effects allows for exploration of concentrated electrolyte structure. Previous mean-field cluster distribution theories have implemented this idea with various levels of restrictions to understand the thermodynamic bulk properties and behavior in the electrical double layer~\cite{mceldrew2020theory,mceldrew2021correlated,mceldrew2021ion,McEldrewsalt2021,goodwin2022gelation,goodwin2023theory,markiewitz2024electric,markiewitz2025ionic,goodwin2025theory}. Here, we define MFAST as a simplified and generalized theory in which prior restrictions and simplifications can be avoided, allowing for the more robust formulation. In this work we apply MFAST to some simple single salt, single solvent systems, but its application to general electrolyte compositions and its limitations are established in more rigorous detail in Ref.~\cite{Compan_PRL} and Ref.~\cite{Compan_PRE}. 

Consider a simple system of one cation (+), one anion (-), and one solvent (s), where the dominant interactions are cation-anion and cation-solvent. Consider that each species $i$ will have some likelihood of being associated to a species $j$, which we call the association probability $p_{ij}$. We assert that each species, $i$, can form $f_{i}$ associations with other species. The functionality, $f_{i}$ can be identified through molecular dynamics (MD) simulation, chemical intuition, or existing experimental techniques. For simplicity, each site is considered independent of the state of the other sites. From the site independence, the distribution of local solvation environments, $\mathcal{P}_i(\{n_j\})$, is a multinomial distribution for the cations and a binomial distribution for the anions and solvent:
\begin{equation}
    \label{PC_LMD}
    \mathcal{P}_{+}(n_-,n_s) = \frac{f_+!}{n_-!n_s!\left(f_+-n_--n_s\right)!}p_{+-}^{n_-}p_{+s}^{n_s}\left(1-p_{+-}-p_{+s}\right)^{f_+-n_--n_s}
\end{equation}
\begin{equation}
    \label{A_LMD}
    \mathcal{P}_{-}(n_+) = \frac{f_-!}{n_+!\left(f_--n_+\right)!}p_{-+}^{n_+}\left(1-p_{-+}\right)^{f_--n_+}
\end{equation}
\begin{equation}
    \label{S_LMD}
    \mathcal{P}_{s}(n_+) = \frac{f_s!}{n_+!\left(f_s-n_+\right)!}p_{s+}^{n_+}\left(1-p_{s+}\right)^{f_s-n_+}
\end{equation}

\noindent where $n_j$ is the number of species $j$ coordinated to species $i$. Overall from these likelihoods of a species $i$ to be in microstate $k$, $\mathcal{P}_{i}(k)$, one can calculate the concentrations of these microstates: $c_{i|k} = c_i\mathcal{P}_{i}(k)$. 

In this work, we define the “free” microstates as clusters with no ionic associations, $\mathcal{P}_{i}(0)$. Alternative definitions of microstates could be defined based on what kind of associations lead to distinct variations in properties, or what kind of associations can be experimentally probed. 

MFAST is established through a system of equations that govern the association probabilities. First, the number of associations present is a conserved quantity that provides a set of conservation equations. For the cation-anion associations,
\begin{equation}
    \label{CA_CoA}
    f_+c_+p_{+-} = f_-c_-p_{-+} = c_{+-}
\end{equation}

\noindent and for the cation-solvent,
\begin{equation}
    \label{CS_CoA}
    f_+c_+p_{+s} = f_sc_sp_{s+} = c_{+s}
\end{equation}

\noindent Here, $c_{ij}$ is the concentration of $ij$ associations. Second, building on this perspective of sites and associations, one can construct a set of mass action laws around the associated and unassociated sites. For cation-anion associations,
\begin{equation}
    \label{CA_MAL}
    K_{+-} = \exp\left(-\frac{\Delta g_{+-}}{k_BT}\right)= \Gamma_{+-} \frac{c_{+-}}{c_{+\o}c_{-\o}}
\end{equation}

\noindent and for cation-solvent associations,
\begin{equation}
    \label{CS_MAL}
    K_{+s} = \exp\left(-\frac{\Delta g_{+s}}{k_BT}\right)= \Gamma_{+s} \frac{c_{+s}}{c_{+\o}c_{s\o}}
\end{equation}

\noindent Here, $K_{ij}$ is the equilibrium constant, $\Delta g_{ij}$ is the Gibbs free energy of forming a short-range association between species $ij$, $\Gamma_{ij}$ is the quotient of activity coefficients, and $c_{i\o}$ is the concentration of open sites of species $i$: $c_{i\o}=f_ic_i\left(1-\sum_kp_{ik}\right)$. In this structure the thermodynamic influence of the short-range associations on the local solvation environment is explicit. From our formulation, the previous theories can be formally defined by choosing the inverse molar volume of one of the species ($N_A^{-1}v_i^{-1}$) for all $\Gamma_{ij}$, such as the solvent or cation volume~\cite{mceldrew2020theory,mceldrew2021ion,McEldrewsalt2021,goodwin2023theory,markiewitz2024electric,markiewitz2025ionic,goodwin2025theory}. Additionally in these prior works, they assert a restriction of incompressibility.

In this work, we assert that the quotient of activity coefficients is equal: $\Gamma_{+-}=\Gamma_{+s}$. Additionally for simplicity, we assert that the cations always have a full solvation shell: $p_{+-}+p_{+s}=1$. This approximation, commonly called the sticky cation approximation, has been shown to typically be a reasonable approximation~\cite{mceldrew2021ion}. The sticky cation approximation requires cations to have a full solvation shell; therefore, the likelihood of the cation's free microstate takes the form of $\mathcal{P}_{+}(n_-=k,n_s=f_+-k)$. Additionally, the sticky cation approximation introduces a singularity in the mass action laws that can be removed by dividing Eqn.~\eqref{CA_MAL} by Eqn.~\eqref{CS_MAL}, resulting in,
\begin{equation}
    \label{S_MAL}
    K_+=\frac{K_{+-}}{K_{+s}} = \frac{p_{-+}\left(1-p_{s+}\right)}{p_{s+}\left(1-p_{-+}\right)}.
\end{equation}

Given the Gibbs free energy of solvent displacement by an anion, $\Delta g_+=\Delta g_{+-} - \Delta g_{+s} = -k_BT\ln{K_+}$, one can solve Eqns.~\eqref{CA_CoA}-\eqref{CS_CoA} with Eqn.~\eqref{S_MAL}, $\Gamma_{+-}=\Gamma_{+s}$, and $p_{+-}+p_{+s}=1$, and can obtain the association probabilities as well as the various microstates at a given concentration. 

For a solvent-in-salt electrolyte, under the sticky cation approximation, the association probabilities can be solved for explicitly as a function of $K_+=\exp(-\Delta g_+/k_BT)$, the functionalities ($f_i$), and the solvent-salt mole ratio ($r_{s}=c_{solvent}/c_{salt}$), by first solving for $p_{+-}$:
\begin{equation}
    \label{Analytic_Prob_ppm}
    p_{+-} = \frac{f_sr_s-f_++K_+\left(f_++f_-\right)-\sqrt{\left(K_+\left(f_--f_+\right)+f_sr_s+f_+\right)^2+4\left(K_+-1\right)f_+f_sr_s}}{2\left(K_+-1\right)f_+}
\end{equation}

\noindent By invoking the sticky cation approximation, one can calculate $p_{+s}=1-p_{+-}$. Additionally through the conservation of associations, we can obtain $p_{-+}=f_+p_{+-}/f_-$ and $p_{s+} = f_+p_{+s}/f_sr_s$.

\section{Cluster Effective Medium Conceptualization}
Cluster effective medium theory (CEM) originates through application of both microscopic and macroscopic physics to capture macroscopic properties such as molecular diffusivity, electrical conductivity, thermal conductivity, and dielectric permittivity~\cite{Compan_PRL,Compan_PRE}. Microscopically, it posit that the local solvation environment of a species determines which pathways are accessible for its molecular contribution to the effective properties. To capture these distinct microscopic classifications, one needs a statistical theory of short-range associations such as MFAST used here creating the MFAST-CEM framework. Macroscopically, it asserts that the solution composition can lead to regimes of distinct properties that must be averaged to obtain the effective macroscopic properties for said region and solvation resolved species. Here, one can account for these effects with ideas from effective medium theory, which have long been used to predict effective properties~\cite{maxwell1873treatise,garnett1904xii,wiener_abhandlungen_1912,bruggeman1935berechnung,hashin_variational_1962,hashin_variational_1962-1,torquato2002random}. In short, one arrives at generalized mixing rules for concentrated electrolytes:
\begin{equation}
    \label{Unified}
    \sigma^{eff} = f\left(\{\phi_i\},\{\sigma_i\}\right)
\end{equation}

\noindent Here, $\sigma^{eff}$ is the effective macroscopic property, e.g. electrical conductivity, $\{\phi_i\}$ is the set of the domains' volume fractions, $\{\sigma_i\}$ is the corresponding set of properties in the domains, and $f\left(\{\phi_i\},\{\sigma_i\}\right)$ is the mixing rule used to average the domains properties. From our assertion that the local solvation environments governs species contribution to macroscopic properties, the domains can be classified by the molecular microstates:
\begin{equation}
    \label{g_phi}
    \phi_i = g\left(\{\varphi_j\},\{\theta_j\}\right)
\end{equation}

\noindent Here, $\{\varphi_j\}$ is the set of species volume fractions, $\{\theta_j\}$ is the set of molecular microstates present, and $g\left(\{\varphi_j\},\{\theta_j\}\right)$ maps the individual domains volume fractions. In some cases, this mapping can be as simple as $\phi_i = \varphi_i$ or more complex depending on the microstates. 

To utilize cluster effective medium theory, one needs the following: (1) a theory of how these “pure phase” physical property interact and can be averaged (2) the equilibrium distribution of molecular clusters, and (3) a quantification of the “pure phase” physical properties and how they depend on the solution. These characteristic “pure phase” properties are currently parameterized by experiments, but could adapt independent microscopic theories capable of describing local dynamic responses. A rigorous formalization and analysis of cluster effective medium theory has been conducted by Markiewitz \textit{et al.} in Ref.~\cite{Compan_PRL,Compan_PRE}. For the parameterization used in the main text and in the supplemental information, see Extended Data Tables 1-3. 

\section{Criteria for resolving association free energies from vibrational spectroscopy}~\label{Criteria}
In order to utilize the current protocol, four guiding principles should be taken into account. These principles govern the applicability, reliability, and accessibility of extracting the association free energies from vibrational spectroscopy. These criteria arise from considering: (1) whether the species has active vibrational modes that shift in energy when associated to an ion; (2) whether enough of the species exists for the equipment to detect it; (3) whether the solution is well-mixed; and (4) whether there are enough distinguishable vibrational modes to uniquely determine the local structuring.

\subsection{Vibrational Activity Restriction}
\begin{figure}[h!]
     \centering
     \includegraphics[width=1\textwidth]{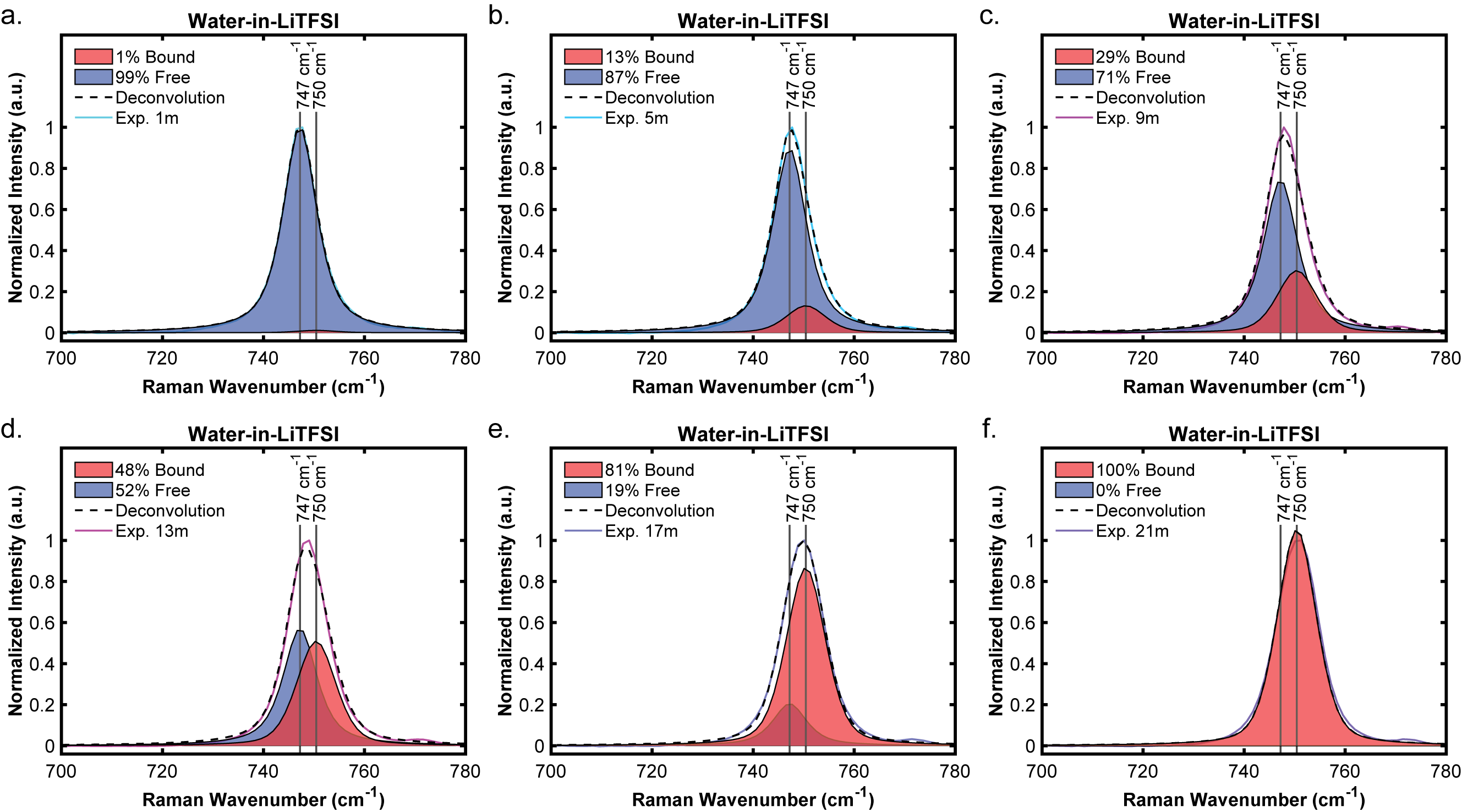}
     \caption{Sample decomposition of TFSI$^-$ Raman spectrum for Water-in-LiTFSI.}
     \label{fig:LiTFSI_Raman_Decomp}
\end{figure}

In order to determine the fraction of free vs associated species, the species must have active vibrational mode(s) that shifts upon a short-range association as depicted in Figure~\ref{fig:LiTFSI_Raman_Decomp}. One must exercise caution in interpreting vibrational mode shifts, as some species, such as hexafluorophosphate (PF$_6^-$), do not display discernible and consistent shifts from changes in local solvation environments. Additionally, some species like water indeed display vibrational shifts, however, these changes are not directly correlated with water's first solvation shell as the number of donors and acceptors effect its shift. As a result of this complexity, water vibrational modes were not interpreted in this work. Lastly, there can be overlapping peaks from different species. This overlap provides an additional challenge to uniquely distinguishing vibrational modes. Overlapping peaks can still be deconvoluted, but the uncertainty in their extracted equilibrium distribution of microstates will be amplified. 

\subsection{Resolution Restriction}
\begin{figure}[h!]
     \centering
     \includegraphics[width=1\textwidth]{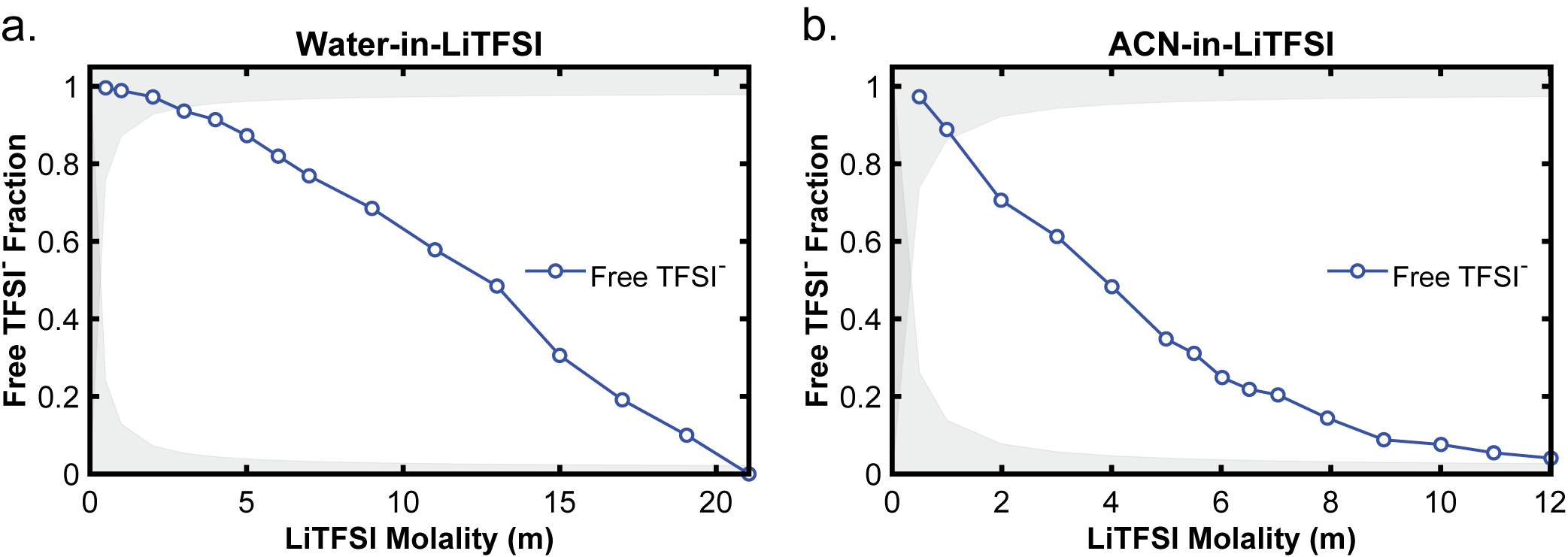}
     \caption{Sample resolution window for free TFSI$^-$ likelihood from vibrational spectroscopy. Gray regions indicate where $\mathcal{P}_-(0)$ exceeds the resolution bounds. a. Water-in-LiTFSI. b. ACN-in-LiTFSI.}
     \label{fig:ACN_Res}
\end{figure}

When applying and analyzing vibrational spectra, one should be cautious of measurements collected outside of the detection limits of the equipment. For vibrational spectroscopy, this detection limit indicates the number density of species below which the noise-to-signal ratio becomes undesirable. In this work, it is desirable that the total number density of non-associated (e.g. free+SSIP) and associated (e.g. CIP+AGG) species should be above the detection limit, otherwise the calculated fraction of non-associated species will be noisy. For the analysis employed here, the resolution window for fraction of non-associated species is defined as,
\begin{equation}
    \label{Free_Res}
    \frac{R}{C_{i}}\leq\mathcal{P}_i(0)\leq1-\frac{R}{C_{i}}
\end{equation}

\noindent where $R$ is the number density of the detection limit, here we used $R\approx 10^{26}~m^{-3}$, $C_{i}$ is the number density of the species $i$, and $\mathcal{P}_i(0)$ is the fraction of species $i$ that is free/SSIP. This restriction is how regions of low signal-to-noise ratios were determined. Given the concentrations were recorded in molalities, we used a constant density approximation to calculate an effective number density ($C^*_{i}$) to determine initial resolution bounds. A detailed procedure for using the constant density approximation is detailed in Ref.~\cite{Compan_PRL,Compan_PRE}. For the ionic species' effective number density, $C^*_\pm=\left(v_++v_-+v_sm^{-1}M_{s}^{-1}\right)^{-1}$, and for the solvent's effective number density, $C^*_s=v_s^{-1}\left(1-C^*_\pm\left(v_++v_-\right)\right)$, where $v_i$ are the volume of an individual molecule of species $i$, m is the molality, and $M_{s}$ is the molar mass of the solvent. An example for Water/ACN-in-LiTFSI is shown in Figure~\ref{fig:ACN_Res}.

\subsection{Well-mixed Restriction}
To employ our approach, the solution must be well-mixed, such that when sampling a finite volume with vibrational spectroscopy it is representative of the whole solution. In the limit of a system that has undergone precipitation, the probabilities extracted will reflect the values at the concentration remaining in liquid solution. Therefore, poorly mixed systems (e.g. with precipitation, gelation, multi-phases) could result in violation of certain model assumptions such as constant functionality. 

\subsection{Well-posed Restriction}
The robustness of MFAST allows individuals to account for a myriad of associations and functionalities unlike prior theories, discussed in Section~\ref{ST_SRA_Sec}. Through incorporating additional kinds of associations, the number of experimental measurements required to determine the Gibbs free energy of association will vary. Mathematically this accounting creates a system of equations, therefore to use the experimental-theoretical framework one must have sufficient data and/or reasonable approximations to make the system of equations well-posed. We can enumerate the number of vibrational resolvable feature and/or approximations necessary with direct counting. If one has $N$ species and they can form short-range associations with themselves one would need $N^2$ pieces of additional information. However, in these systems, like-like associations are uncommon or considered background as in the case of water-water interactions. Therefore consider a system with $N_+$ cations, $N_-$ anions, and $N_s$ solvents (allowing for different solvents to form short-range associations), here the conservation of associations and mass action laws provides $2\left(N_+N_-+N_+N_s+N_-N_s+\binom{N_s}{2}\right)$ equations and creates $3\left(N_+N_-+N_+N_s+N_-N_s+\binom{N_s}{2}\right)$ unknowns. Assuming we know each species' concentration, functionality, and the quotient of activity coefficients, all of which are typically accessible without molecular dynamic simulations. For the problem to be well-posed, $N_+N_-+N_+N_s+N_-N_s+\binom{N_s}{2}$ independent experimental observations and/or approximations are needed. For most applications, the $N_-N_s$ and $\binom{N_s}{2}$ terms are not necessary as the anion-solvent and solvent-solvent interactions are typically viewed as negligible compared to the cation pairwise interactions, i.e. only $N_+N_- + N_+N_s$ independent experimental observations and/or approximations are typically needed.

In short, generally one would need $N_+N_-+N_+N_s+N_-N_s+\binom{N_s}{2}$ independent and distinguishable active vibrational modes. For example, using Raman to probe the fraction of free anions would be one observable. If the solvent also has distinguishable free vs. associated vibrational modes, this provides another observable.

One can overcome the large number of observations through varying degrees of simplifications. The most common approximation used in prior theories has been that the anions are not strongly solvated by the solvents. This simplification reduces the number of observations needed by $N_-N_s$. A common simplification for mixed solvents solutions is that the solvents do not strongly interact, thereby reducing the number observations needed by $\binom{N_s}{2}$. Another assertion one can make is the “sticky” ion approximation, where one asserts an ion has all of its sites occupied. This simplification reduces the number of observables needed by one for each “sticky” ions assumed. This assumption has been used for cations, termed the “sticky cation” approximation, thus reducing the number of observations needed by $N_+$. Additionally, when invoking the “sticky” ion approximation, one must take ratios of the mass action laws to eliminate the singularities in the applicable equations.

\subsubsection{Examples}
To demonstrate the theoretical robustness of our experimental-theoretical framework, we consider diverse sample electrolytes: Water-in-Salt (WiSE), Solvent-in-Salt (SiSE), Water-in-Bisalt (WiBSE), Conventional Battery electrolytes (CBE), and Localized High Concentration Electrolyte (LHCE). In each of these cases, we will identify the number of observables needed and simplifying protocols.

For WiSEs in the general framework, three observations would be needed. However as water's vibrational spectra does not provide meaningful information pair-wise local associations, one typically will only have one experimental observation from the anion's free peak. Therefore in this case, we need at least one approximation. In WiSEs' the anions have been shown to be weakly solvated, hence one can neglect the solvent-anion interactions. Additionally, the “sticky cation” approximation has been demonstrated in various prior works to perform well for WiSEs reducing the number of observables needed by one. Overall, measuring the fraction of free/SSIP anions with vibrational spectroscopy allows one to determine $\Delta g_+ = \Delta g_{+-} - \Delta g_{+s}$.

For SiSEs, three observations are necessary. Typically one can distinguish the anion's free peak. Additionally, some solvents can provide free or associated information. Leveraging these two measurements means only one approximation may be necessary. In short, by measuring the fraction of free/SSIP anions and free solvent with vibrational spectroscopy one can obtain both $\Delta g_{+-}$ and $\Delta g_{+s}$. Note that in some cases, when the cation is around its maximum coordination only $\Delta g_+$ can be determined as a result of the singularity in the individual mass action laws. This effect is observed for some of the ACN-in-LiTFSI measurements.

For WiBSEs with one cation and two anions, at most five observations would also be needed. Once again as water does not provide meaningful information of local association, one typically will only have at most two experimental observation from the anions' free peaks. As with WiSE, in most electrolytes the anion-solvent interactions can be viewed as weak allowing them to be neglected. This simplification reduces the number of observations by two. Similar to WiSE's we can assert the “sticky cation” approximation to close the system of equations. Therefore, by measuring the fraction of free/SSIP anions with vibrational spectroscopy one can obtain both $\Delta g_+^{s\rightarrow-} = \Delta g_{+-} - \Delta g_{+s}$ and $\Delta g_+^{s\rightarrow\ominus} = \Delta g_{+\ominus} - \Delta g_{+s}$, where $\ominus$ represents the second anion.

For simple CBEs, consider a solution with a cation, anion, and two solvents, so at most six observations would be required. Here, we can have at most three independent free peaks from the anion and solvents. As with typical electrolytes, the anion-solvent interactions are negligible, which reduces the number of observations needed by two. This simplification means we can choose between two different approximations: the “sticky cation” approximation or neglect solvent-solvent interactions. Therefore, by measuring the fraction of free/SSIP anions and free solvents with vibrational spectroscopy one could obtain $\Delta g_+^{s_1\rightarrow-} = \Delta g_{+-} - \Delta g_{+s_1}$, $\Delta g_+^{s_2\rightarrow-} = \Delta g_{+-} - \Delta g_{+s_2}$, and $\Delta g_+^{s_1\rightarrow s_2} = \Delta g_{+s_2} - \Delta g_{+s_1}$ using the “sticky cation” approximation or $\Delta g_{+-}$, $\Delta g_{+s_1}$, and $\Delta g_{+s_2}$ assuming negligible solvent-solvent interactions.

For simple LHCEs, consider an electrolyte with a cation, anion, solvent, and diluent. As with the CBE case, one will need at most six observations to fully define the system of equations. In terms of active free peaks, there should be at most two from the anion and the solvent with a potential third from a free diluent peak. Moreover, in these systems, the diluent interactions are typically assumed to negligible, reducing the number of unknowns by three and removing the potential utility of a free diluent peak. As with the other cases, solvent-anion interactions may be negligible, reducing the number of observations necessary by one. Therefore, by measuring the fraction of free/SSIP anion and free solvent with vibrational spectroscopy one could obtain $\Delta g_{+-}$ and $\Delta g_{+s}$. Note that in the case of LHCE's, micelle-like structures have been observed. Therefore, the nature of the Gibbs free energy of associations and how to utilize them may be more sophisticated than in the simpler cases of concentrated electrolytes discussed above.

\section{Mean-Field Cluster Distribution Theories}~\label{MFCDT}

The mean-field cluster distribution theories are a class of models that employ short-range associations to capture large branching aggregated structures. These approaches originate in polymer physics to understand the aggregation and gelation in thermoreversible polymer solutions~\cite{flory1953principles,stockmayer1943theory,stockmayer1952molecular,tanaka1989,tanaka1990thermodynamic,tanaka2002}. Recently, these ideas were extended to concentrated electrolyte solutions in the bulk and the electrical double layer~\cite{mceldrew2020theory,mceldrew2021correlated,mceldrew2021ion,McEldrewsalt2021,goodwin2022gelation,goodwin2023theory,markiewitz2024electric,markiewitz2025ionic,goodwin2025theory}. Each of these approaches exhibit variations in treatment,especially for treatments after a percolation threshold is reached. However at their core these approaches, the dominant challenge is combinatorial accounting of the possible configurations of large clusters. To overcome this challenge, the structures are assumed to follow a Cayley-tree structure, i.e. no loops/cycles are present in the system. 

Through using MFAST one can still employ mean-field cluster distribution theories by restricting the concentrated electrolytes considered. These restrictions are ones such as incompressibility and the number or kinds of associating electrolytes present. MFAST's connection to mean-field cluster distribution theories arises from their shared reliance on association probabilities. Here, we will strictly consider the connection for these solvent-in-salt solutions in the bulk, under the sticky cation approximation and using the exact Gibbs free energy of cation associations measured via Raman spectroscopy, instead of the uncertainty weighted average we use for the macroscopic and thermodynamic predictions.

\subsection{Predictions}
Through establishing an equilibrium between the constituent species forming clusters and invoking a Flory-Huggins type free energy difference, one can evaluate the structural behaviors in these systems. Here, we are specifically interested in properties connected to the concentrated electrolyte formulation of this class of theories for these solvent in salt solutions under the sticky cation approximation~\cite{mceldrew2020theory,mceldrew2021ion,markiewitz2025ionic}. In this approach, one can derive the cluster distribution function. Differing slightly from the previous work, we converted from the volume fraction notation into a dimensionless incompressible concentration. This change is done by converting them into a dimensionless number densities ($\tilde{C}_i^* = C_i^*v_s$) under an incompressibility assumption from the molality~\cite{Compan_PRL,Compan_PRE}. 

\begin{figure}[h!]
     \centering
     \includegraphics[width=1\textwidth]{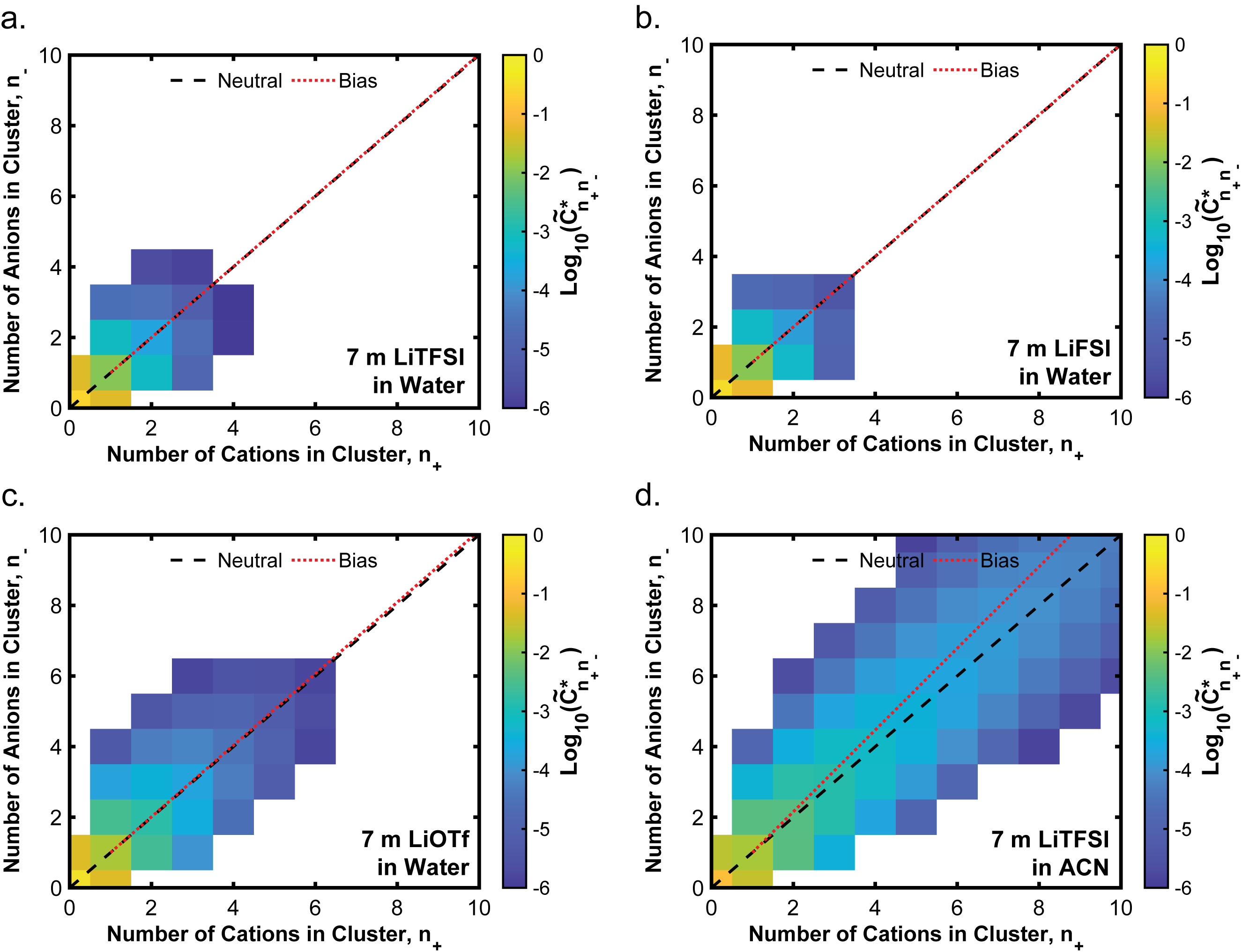}
     \caption{Cluster distributions predictions for Solvent-in-Salt electrolytes at 7 m. a. Water-in-LiTFSI. b. Water-in-LiFSI. c. Water-in-LiOTf. d. ACN-in-LiTFSI. The theory is parameterized as shown in Extended Data Table 1 and modeled at 25$^\circ$C.}
     \label{fig:CDF}
\end{figure}

The cluster distribution function describes how the distribution of multi-ion clusters in the concentrated electrolyte solution,
\begin{equation}
    \label{CDF}
    \tilde{C}_{n_+n_-}^* = f_+^{n_+}f_-^{n_-}W_{n_+n_-}\left(\frac{K_+}{r_s\mathcal{P}_s(0)}\right)^{n_++n_--1}\tilde{C}_{salt}^{*}\mathcal{P}_+(0)^{n_+}\mathcal{P}_-(0)^{n_-}
\end{equation}

\noindent where $f_+^{n_+}f_-^{n_-}W_{n_+n_-}$ comes from the combinatorial entropy and $W_{n_+n_-}$ is equivalent to a Stockmayer's combinatorial factor,
\begin{equation}
    \label{W_lm}
    W_{n_+n_-} = \frac{\left(f_+n_+-n_+\right)!\left(f_-n_--n_-\right)!}{n_+!n_-!\left(f_+n_+-n_+-n_-+1\right)!\left(f_-n_--n_+-n_-+1\right)!}
\end{equation}

\noindent where $n_+$ is the number of cations in the cluster, $n_-$ is the number of anions in the cluster, and by the sticky cation approximation there must be $f_+n_+-n_+-n_-+1$ solvent molecules in the cluster. Here all terms are analogous to their definition in MFAST, and $\tilde{C}_{salt}^*=\tilde{C}_{+}^*=\tilde{C}_{-}^*$. From the cluster distribution function, we can consider how the common different multi-ion clusters are, the asymmetries in the distribution, and how these effect compare between the different solvent-in-salt electrolytes we studied here at 7 m as shown in Figure~\ref{fig:CDF}.

From the cluster distribution function we can see that large clusters are less prevalent in the Water-in-Salt electrolytes at 7 m compared to ACN-in-LiTFSI. This result is expected as ACN-in-LiTFSI reaches its maximum solubility around 12-13 m, whereas Water-in-Salt electrolytes (LiTFSI, LiFSI, LiOTf) have much higher solubility limits above 20 m at room temperature. Similarly, we can see that the negative charge bias for multi-ion clusters are as prevalent in the WiSEs compared to the ACN-in-LiTFSI. One can quantify this bias by how much more likely one is to have a net negatively or positively charge multi-ion cluster compared to a neutral cluster. Mathematically this leads to the red dotted bias line and the neutral black dashed line in Figure~\ref{fig:CDF} and is discussed in detail in Markiewitz \textit{et al.} for WiSEs~\cite{markiewitz2025ionic}. This bias is effected by the molality and the strength of the Gibbs free energy of cation association. Therefore, Water-in-LiOTf displaying some marginal negative multi-ion bias is expected as it has the largest Gibbs free energy of cation association among the WiSEs we considered here. Additionally, we see a noticeable negative multi-ion bias in the ACN-in-LiTFSI distribution which is expected as it is closer to its maximum solubility and has a largest Gibbs free energy of cation association of the concentrated electrolytes we studied here.

\section{From Raman to Gibbs Free Energy of Association}
Now, we will explicitly demonstrate how vibrational spectroscopy can be analyzed with MFAST for the solvent-in-salt electrolyte solutions discussed in this work. We will denote experimental quantities with a circumflex ($\hat{\mathcal{P}}_i(0)$). 

The explicit MFAST system of equations for these systems can be stated as:
\begin{equation}
    p_{+-}=\frac{f_-}{f_+}p_{-+}
\end{equation}
\begin{equation}
    p_{s+}=\frac{f_+}{f_s}\frac{1}{r_s}p_{+s}
\end{equation}
\begin{equation}
     \exp{\left(-\beta\Delta g_{+-}\right)}=K_{+-} = \frac{\Gamma_{+-}}{f_+c_+}\frac{p_{-+}}{\left(1-p_{+-}-p_{+s}\right)\left(1-p_{-+}\right)}
\end{equation}
\begin{equation}
    \exp{\left(-\beta\Delta g_{+s}\right)}= K_{+s} = \frac{\Gamma_{+s}}{f_+c_+}\frac{p_{s+}}{\left(1-p_{+-}-p_{+s}\right)\left(1-p_{s+}\right)}
\end{equation}

Under the sticky cation approximation where $p_{+-}+p_{+s}=1$, they can be reduced to the following set:
\begin{equation}
    p_{+-}=\frac{f_-}{f_+}p_{-+}
\end{equation}
\begin{equation}
    p_{+s}=1-p_{+-}
\end{equation}
\begin{equation}
    p_{s+}=\frac{f_+}{f_s}\frac{1}{r_s}p_{+s}
\end{equation}
\begin{equation}
    \exp{\left(-\beta\Delta g_+\right)}=K_+=\frac{K_{+-}}{K_{+s}} =\frac{\Gamma_{+-}}{\Gamma_{+s}} \frac{p_{-+}\left(1-p_{s+}\right)}{p_{s+}\left(1-p_{-+}\right)}
\end{equation}

Accounting for the quotients of activity coefficients ($\Gamma_{ij}$) will influence the Gibbs free energy of associations extracted. For simplicity, in this work the effect's of $\Gamma_{ij}$ are neglected meaning non-ideal effects are lumped directly into the $\Delta g_{ij}$ extracted.

Using Raman spectroscopy we can measure the fraction of free/SSIP anions, $\hat{\mathcal{P}}_-(0)$, which is directly related to MFAST parameters by,
\begin{equation}
    \hat{\mathcal{P}}_-(0)=\left(1-p_{-+}\right)^{f_-}
\end{equation}

Additionally, for the case of ACN-in-LiTFSI, we can directly obtain the fraction of free ACN from the Raman spectra. With MFAST, we can write,
\begin{equation}
    \hat{\mathcal{P}}_s(0)=\left(1-p_{s+}\right)^{f_s}
\end{equation}

Adding these experimentally-determined quantities to their respective systems of equations, allows one to solve for all the association probabilities as well as the Gibbs free energy of associations. We can directly write up the expressions in terms of the experimental observables, $\hat{\mathcal{P}}_-(0)$ and $\hat{\mathcal{P}}_s(0)$. For the WiSEs, under the sticky cation approximation:
\begin{equation}
    \exp{\left(-\beta\Delta g_+\right)} = K_+ = \frac{\Gamma_{+-}}{\Gamma_{+s}} \left(\frac{1}{\hat{\mathcal{P}}_-(0)^{1/f_{-}}}-1\right)\times\left(\frac{f_sr_s}{f_+-f_-\left[1-\hat{\mathcal{P}}_-(0)^{1/f_{-}}\right]}-1\right)
\end{equation}

\begin{figure}[h!]
     \centering
     \includegraphics[width=1\textwidth]{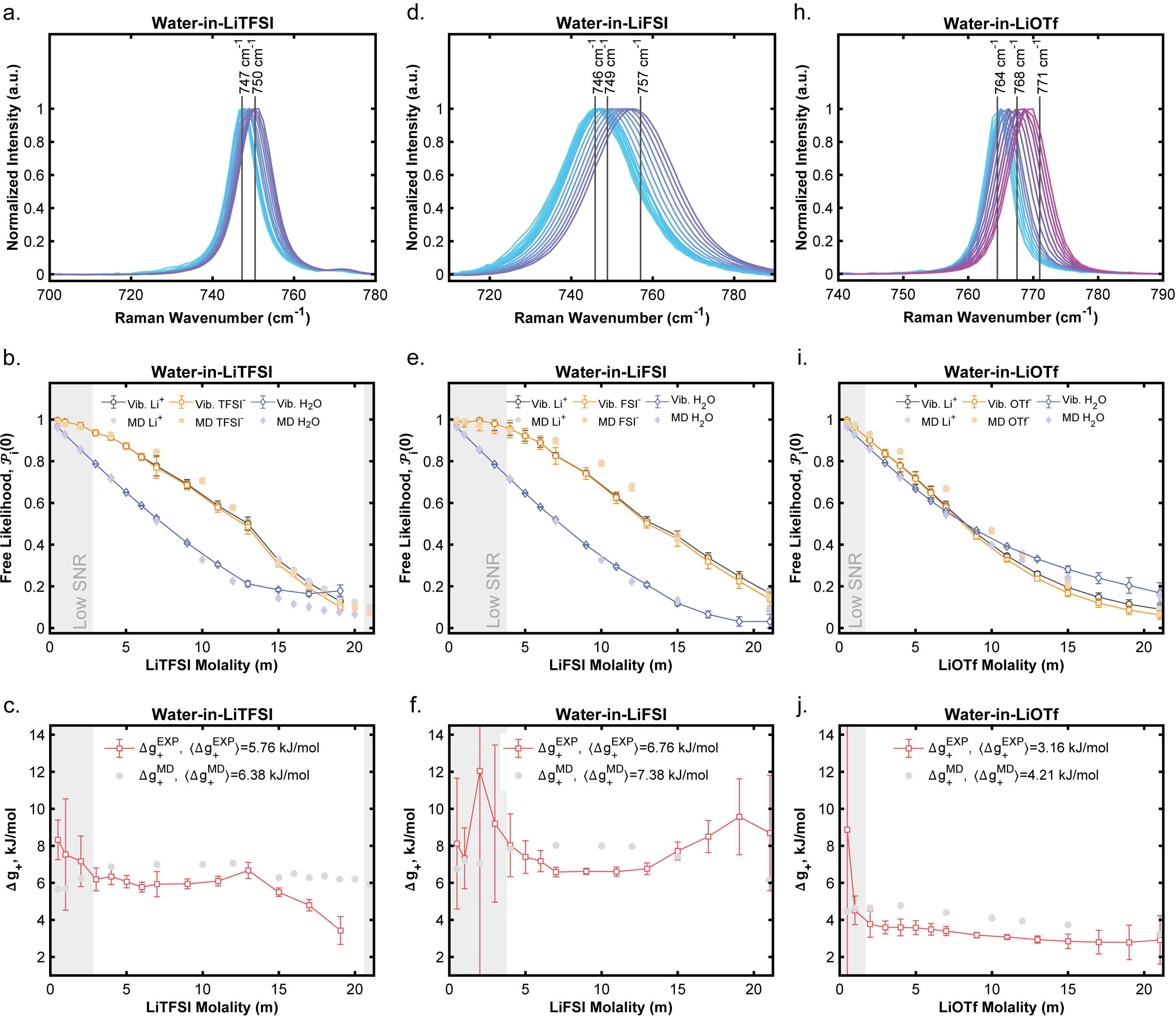}
     \caption{Applying the experimental protocol to extract the Gibbs free energy of association from Raman spectroscopy for Water-in-Salt electrolytes. a,d,h. Displays the vibrational modes of the anion (TFSI$^-$, FSI$^-$, OTf$^-$) shifting in response to cation (Li$^+$) association. b,e,i. Deconvolutes the previous spectras into the free anions' likelihood then using MFAST with the sticky cation approximation to determine the cation and solvent likelihoods. c,f,j. Depicts the Gibbs free energy of association extracted from the experimental protocol and compared against values reported from MD simulations~\cite{mceldrew2021ion}.}
     \label{fig:WiSE_Raman_Process}
\end{figure}

Figure \ref{fig:WiSE_Raman_Process} shows the Raman spectra, calculated anion free likelihoods, and resulting $\Delta g_+$ for Water-in-Li[TFSI/FSI/OTf]. The quotients of activity coefficients are neglected for the WiSEs.

For the SiSEs, in general:
\begin{equation}
     \exp{\left(-\beta\Delta g_{+-}\right)}=K_{+-} = \frac{\Gamma_{+-}}{c_+}\frac{1-\hat{\mathcal{P}}_-(0)^{1/f_{-}}}{\left[f_+-f_-\left(1-\hat{\mathcal{P}}_-(0)^{1/f_{-}}\right)-f_sr_s\left(1-\hat{\mathcal{P}}_s(0)^{1/f_{s}}\right)\right]\hat{\mathcal{P}}_-(0)^{1/f_{-}}}
\end{equation}
\begin{equation}
    \exp{\left(-\beta\Delta g_{+s}\right)}= K_{+s} = \frac{\Gamma_{+s}}{c_+}\frac{1-\hat{\mathcal{P}}_s(0)^{1/f_{s}}}{\left[f_+-f_-\left(1-\hat{\mathcal{P}}_-(0)^{1/f_{-}}\right)-f_sr_s\left(1-\hat{\mathcal{P}}_s(0)^{1/f_{s}}\right)\right]\hat{\mathcal{P}}_s(0)^{1/f_{s}}}
\end{equation}

\begin{figure}[h!]
     \centering
     \includegraphics[width=1\textwidth]{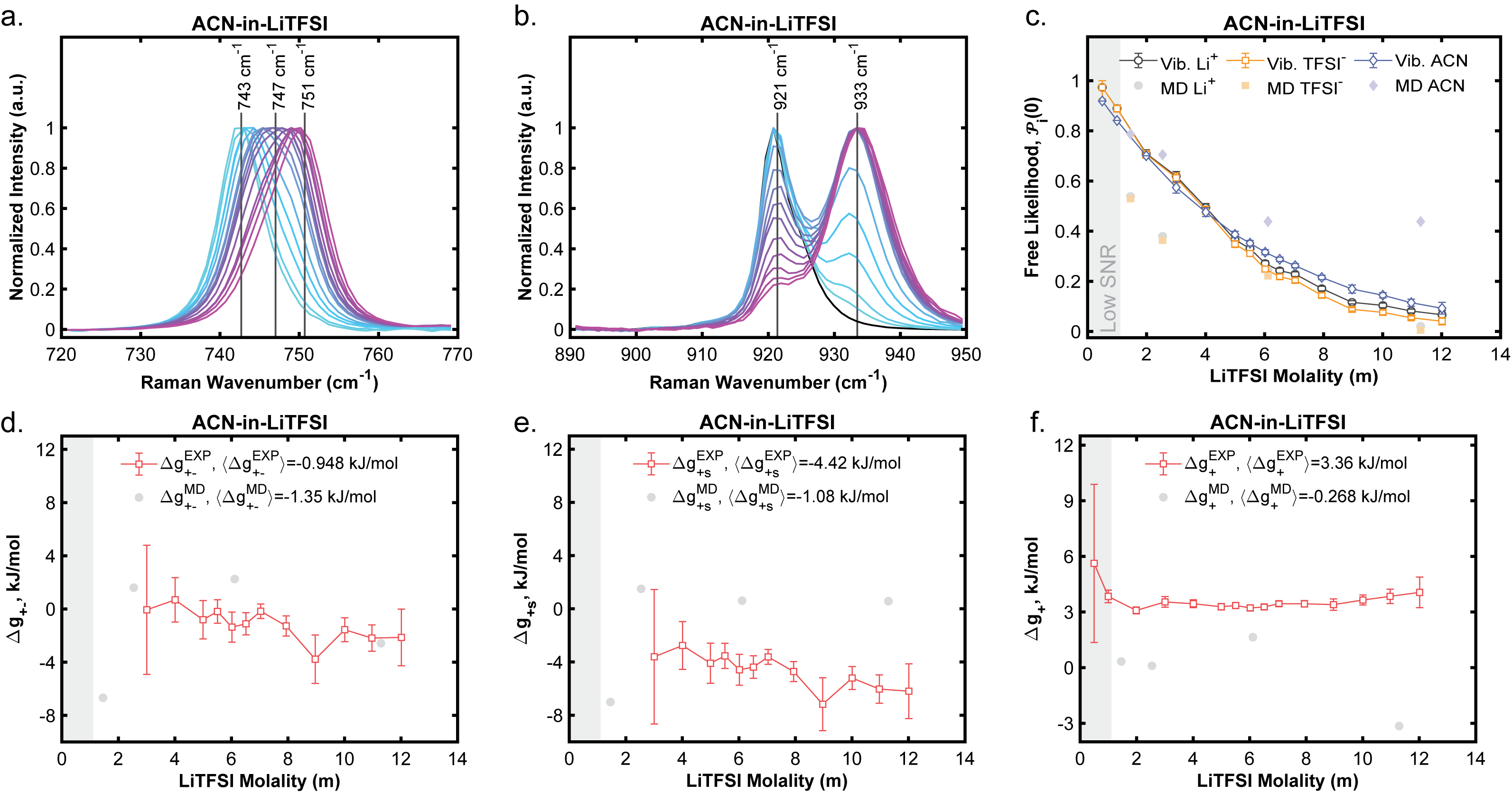}
     \caption{Applying the experimental protocol to extract the Gibbs free energy of association from Raman spectroscopy for ACN-in-LiTFSI. a,b. Displays the vibrational modes of the anion (TFSI$^-$) and solvent (ACN) shifting in response to cation (Li$^+$) association. c. Deconvolutes the previous spectras into the free anion's and solvent's likelihoods then using MFAST to solve for the free cation's likelihood. d,e. Respectively, depicts the Gibbs free energy of cation-anion and cation-solvent association extracted from the experimental protocol and compared against values reported from MD simulations~\cite{aaren2023global}. f. Shows the Gibbs free energy of the solvent-anion displacement reaction extracted from the experimental protocol and compared against values reported from MD simulations~\cite{aaren2023global}.}
     \label{fig:ACN_Raman_Process}
\end{figure}

Figure \ref{fig:ACN_Raman_Process} demonstrates this more general approach with ACN-in-LiTFSI, for which both TFSI$^-$ and ACN have distinct free/bound vibrational modes. For low concentrations, the ACN-in-LiTFSI deconvolutions produced probabilities that were above one by the conservation of associations. For these concentrations, the sticky cation approximation was enforced and only the anion deconvolution was used. Potentially, this effect could arise from the functionality changing from the dilute to concentrated solution. The quotients of activities are treated consistently with literature when no specific formulation of the activity is proposed, i.e. $\Gamma_{+i} = 1$ M.

Overall, the simplicity of MFAST with these experimental observables allows for the general systems to be solved with similar directness. This elegance comes from the conservation of associations, if one is capable of calculating these Gibbs free energies of association then all the association probabilities must be directly extractable from the vibrational spectroscopy, using approximations such as the sticky cation approximation when necessary. In short, as long as the criteria detailed in Section~\ref{Criteria} are satisfied one can directly calculate these association free energies.

\clearpage

\section{From MD to Gibbs Free Energy of Association}
To obtain the Gibbs free energy of short-range associations from MD simulations, the association probabilities were extracted from reported literature~\cite{mceldrew2021ion,aaren2023global}. For the Water-in-Salt electrolytes~\cite{mceldrew2021ion}, these values were directly used to solve for the ratio of equilibrium constants ($K_+$) allowing for $\Delta g_+$ to be extracted. For ACN-in-LiTFSI~\cite{aaren2023global}, using the reported partial solvation numbers $p_{+-}$ and $p_{+s}$ could be directly calculated for a given cation functionality ($f_+=4$). With the solvent-to-salt ratio with a given anion and solvent functionality ($f_-=3$ and $f_s=1$), solving the conservation of association equations from MFAST provides the remaining association probabilities ($p_{-+}$ and $p_{s+}$). Using the mass-action equation in MFAST with the electrolytes concentration provided the equilibrium constants ($K_{+-}$ and $K_{+s}$) assuming the quotient of activity coefficients ($\Gamma_{+i}$) were 1 M. The ratio of the equilibrium constants ($K_+$) can also be obtained. Furthermore, as the $\Gamma_{+i}$s chosen are equal for the cation-anion and cation-solvent site equilibrium, the $K_+$ obtained is equivalent to neglecting the effects of the $\Gamma_{+i}$s. 

\clearpage

\section{Supplemental Figures}

\begin{figure}[h!]
     \centering
     \includegraphics[width=1\textwidth]{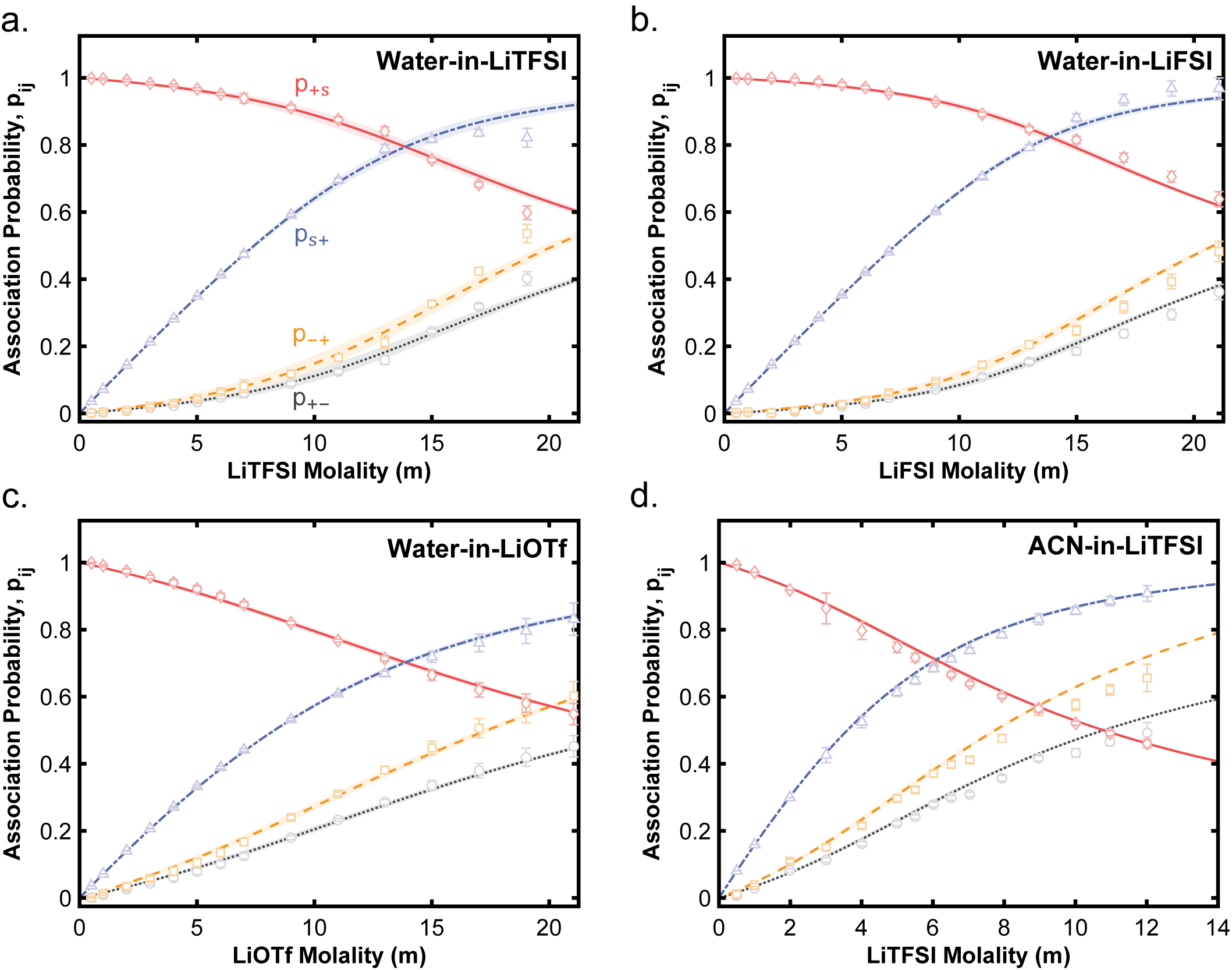}
     \caption{Association probabilities from mean-field associating site thermodynamics (MFAST) theory using individual and averaged Raman-determined $\Delta g_+$. Raman-determined values are markers and lines are from the averaged $\Delta g_+$. a. Water-in-LiTFSI. b. Water-in-LiFSI. c. Water-in-LiOTf. d. ACN-in-LiTFSI.}
     \label{fig:Association_Prob}
\end{figure}

\begin{figure}[h!]
     \centering
     \includegraphics[width=1\textwidth]{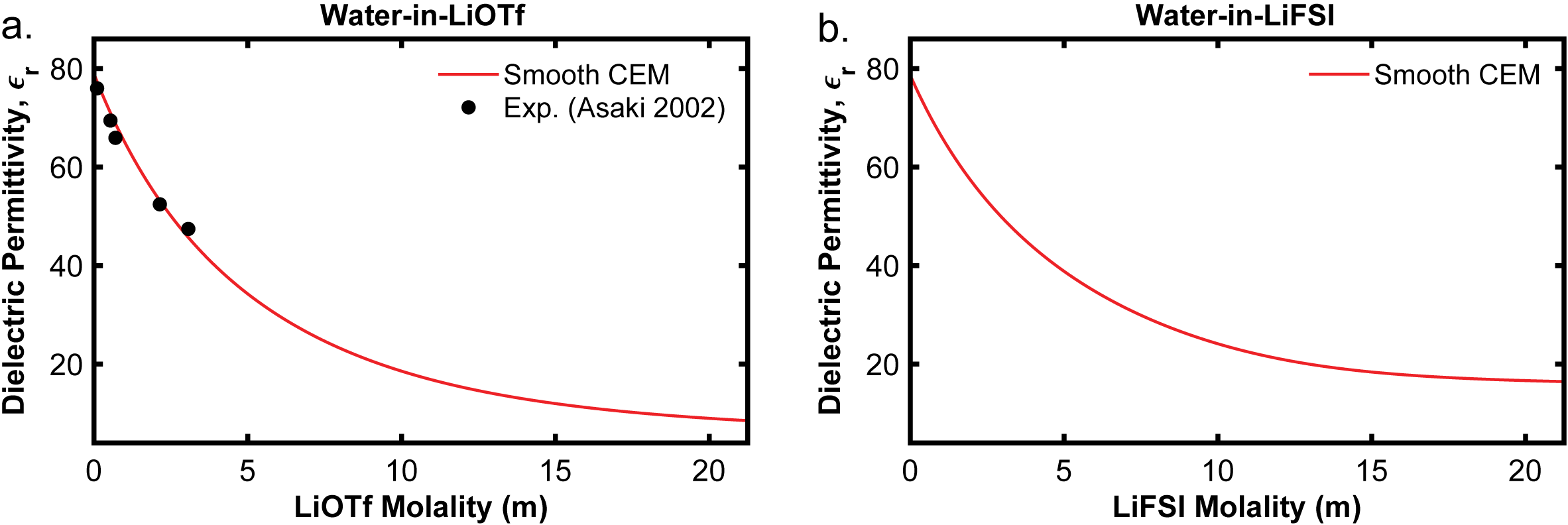}
     \caption{Dielectric permittivity of Water-in-Li[OTf/FSI]. a. Compares the MFAST-CEM framework's predicted relative dielectric permittivity for Water-in-LiOTf to experimental measurements~\cite{asaki2002dielectric}. b. Predicts the relative dielectric permittivity for Water-in-LiFSI using the parameters from Water-in-LiTFSI. The framework is parameterized as shown in Extended Data Table 1 and 2 and applied at 25$^\circ$C to align with the experimental measurements.}
     \label{fig:DIE}
\end{figure}

\begin{figure}[h!]
     \centering
     \includegraphics[width=1\textwidth]{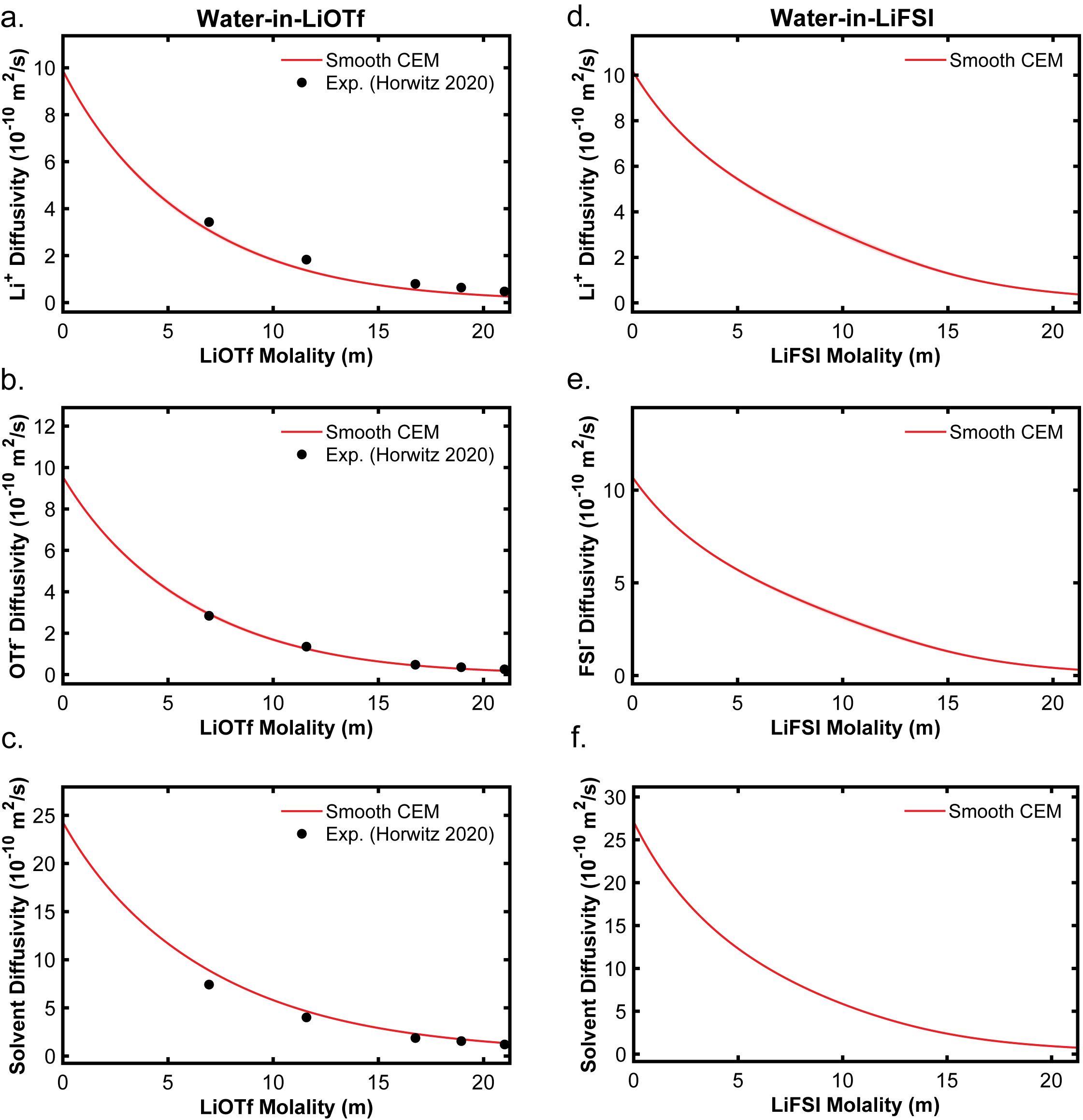}
     \caption{Molecular diffusivity of Water-in-Li[OTf/FSI]. a-c. Displays the MFAST-CEM framework's predictions with the Hashin-Shtrikman upper bound approach for the molecular diffusivity of Li$^+$, OTf$^-$, and water, respectively, from the dilute to super-concentrated regimes compared against experimental data~\cite{horwitz2020mobility}. d-f. Shows the MFAST-CEM framework's predictions with the Hashin-Shtrikman upper bound approach molecular diffusivity of Li$^+$, FSI$^-$, and water, respectively, from the dilute to super-concentrated regimes. The framework is parameterized as shown in Extended Data Table 1 and 3 and modeled at 25$^\circ$C in line with the experimental measurements.}
     \label{fig:Other_WiSE_Diff}
\end{figure}

\begin{figure}[h!]
     \centering
     \includegraphics[width=1\textwidth]{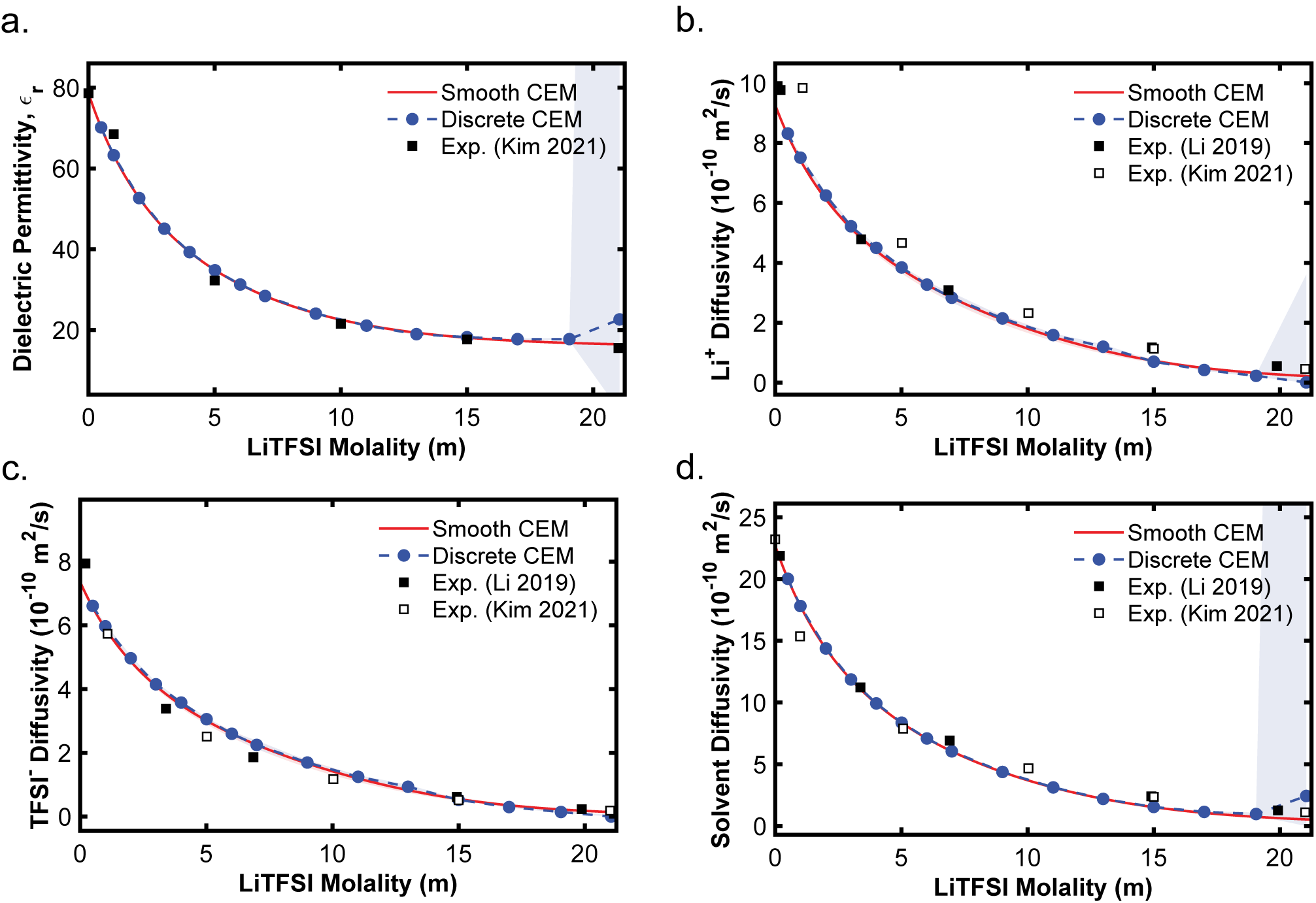}
     \caption{Mean-field associating site thermodynamics with cluster effective medium (MFAST-CEM) framework using the specific and averaged values(s) of the association free energies to predict the dielectric permittivity and molecular diffusivity for Water-in-LiTFSI. a. Shows the MFAST-CEM framework's predictions with the Hashin-Shtrikman upper bound approach against experimental measurements~\cite{kim2021dynamic}. (b-d) Displays the MFAST-CEM framework's predictions with the Hashin-Shtrikman upper bound approach for the molecular diffusivity of Li$^+$, TFSI$^-$, and Water, respectively, from the dilute to super-concentrated regimes compared against experimental data~\cite{li2019transport,kim2021dynamic}. The framework is parameterized as shown in Extended Data Tables 1-3 and modeled at 25$^\circ$C in line with the experimental measurements.}
     \label{fig:CEM_Comp}
\end{figure}

\begin{figure}[h!]
     \centering
     \includegraphics[width=1\textwidth]{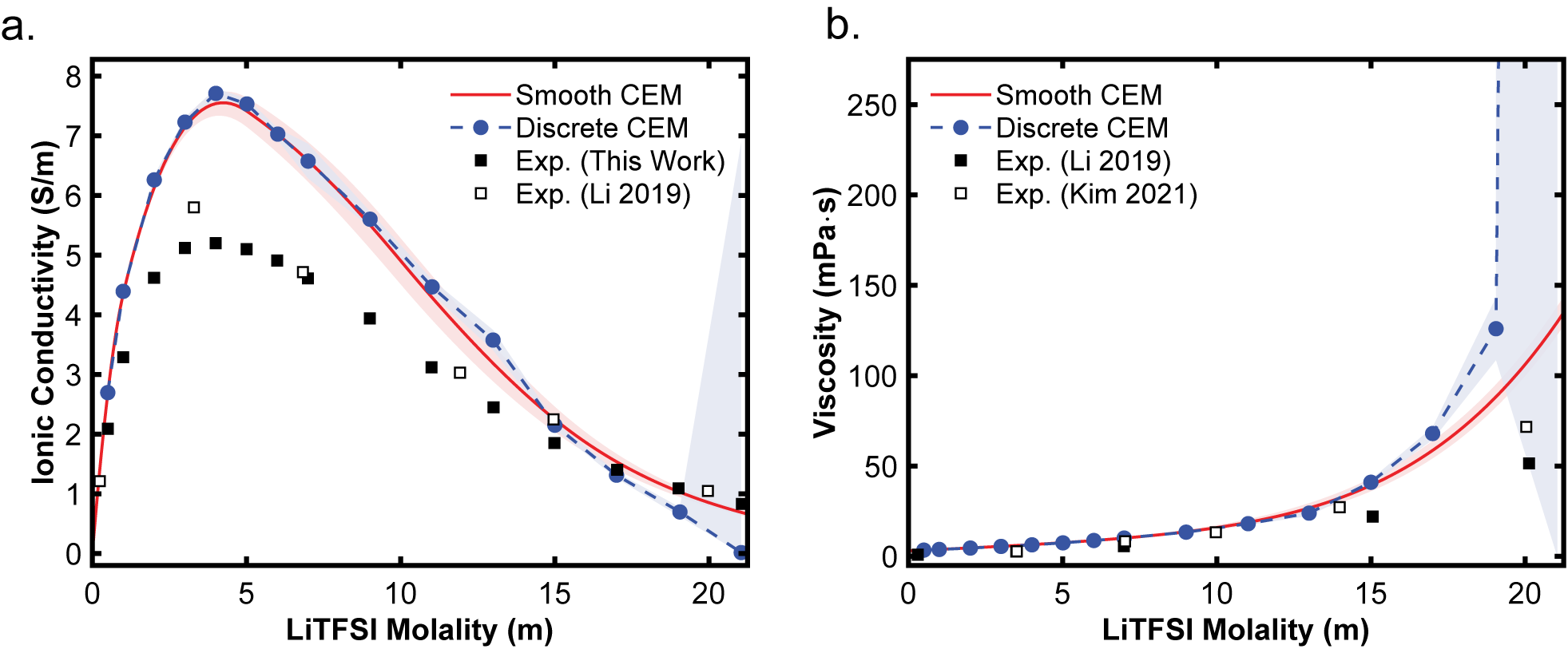}
     \caption{Extension beyond CEM theory using the specific and averaged values(s) of the association free energies to predict ionic conductivity and viscosity for Water-in-LiTFSI. a. Shows the unscaled ionic conductivity vs. LiTFSI concentration from the extension of Nernst-Einstein theory to the effective dilute electrolyte representation of LiTFSI compared against experimental measurements~\cite{li2019transport}. b. Displays the viscosity vs. LiTFSI concentration from the extension of Stokes-Einstein theory to the effective dilute electrolyte representation of LiTFSI compared against experimental measurements~\cite{li2019transport,kim2021dynamic}. The framework is parameterized as shown in Extended Data Table 1 and 3 and modeled at 25$^\circ$C in line with the experimental measurements.}
     \label{fig:Transport_Comp}
\end{figure}

\begin{figure}[h!]
     \centering
     \includegraphics[width=1\textwidth]{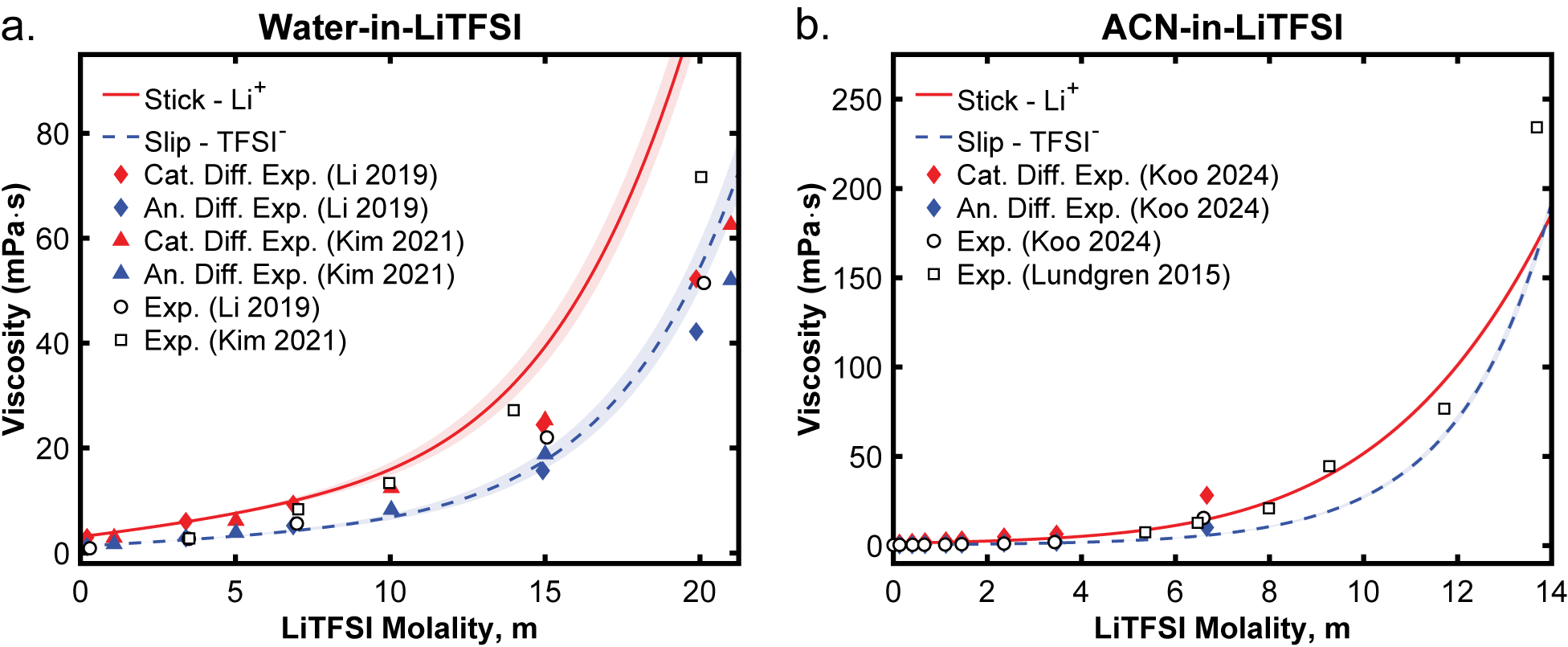}
     \caption{Viscosity extension beyond CEM theory using Stokes-Einstein relationship. Lines represent the Stokes-Einstein relationship predictions from the MFAST-CEM framework predicted ionic diffusivity with solid being Li$^+$ using the stick boundary condition and dashed being TFSI$^-$ using the slip boundary condition. The filled markers represent the Stokes-Einstein relationship predictions from the experimentally measured diffusivities using the ion's respective boundary conditions. The unfilled markers represent the experimental measured viscosities. a. Shows these viscosity predictions for Water-in-LiTFSI from extending CEM theory and experimental diffusivities against experimental viscosities~\cite{li2019transport,kim2021dynamic}. b. Displays these viscosity predictions for ACN-in-LiTFSI from extending CEM theory and experimental diffusivities against experimental viscosities~\cite{koo2024low,lundgren2015characterization}. The MFAST-CEM framework is parameterized as shown in Extended Data Table 1 and 3 and modeled at 25$^\circ$C in line with the experimental measurements. Overall, the two predictions from the extension beyond CEM theory appear to bound the measured viscosity. Directly using the ionic diffusivities provides similar predictions to the framework and typically aligns with the anion-based MFAST-CEM predictions.}
     \label{fig:SI_Viscosity_Comp}
\end{figure}

\clearpage

\section{Supplemental Tables}

\begin{table}[h!]
\caption{Error in dielectric permittivity predictions from the mean-field associating site thermodynamics with cluster effective medium framework. $^a$ Experimental data reported in Ref.~\cite{kim2021dynamic} at 25$^\circ$C. $^b$ Experimental data reported in Ref.~\cite{asaki2002dielectric} at room temperature. $^c$ Experimental data reported in Ref.~\cite{koo2024low} at 25$^\circ$C.}
\label{tab:Die_Error}
\begin{tabular}{c|ccc|}
\cline{2-4}
 & \multicolumn{3}{c|}{Dielectric Permittivity} \\ \cline{2-4} 
 & \multicolumn{1}{c|}{MAE} & \multicolumn{1}{c|}{MAPE} & Pearson's $r$ \\ \hline
\multicolumn{1}{|c|}{\textbf{Water-in-LiTFSI}$^a$} & \multicolumn{1}{c|}{1.688} & \multicolumn{1}{c|}{4.76\%} & 0.997 \\ \hline
\multicolumn{1}{|c|}{\textbf{Water-in-LiOTf}$^b$} & \multicolumn{1}{c|}{1.657} & \multicolumn{1}{c|}{2.70\%} & 0.996 \\ \hline
\multicolumn{1}{|c|}{\textbf{ACN-in-LiTFSI}$^c$} & \multicolumn{1}{c|}{0.953} & \multicolumn{1}{c|}{3.45\%} & 0.983 \\ \hline
\multicolumn{1}{|c|}{\textbf{ACN-in-LiTFSI (MD)}$^c$} & \multicolumn{1}{c|}{0.790} & \multicolumn{1}{c|}{3.12\%} & 0.982 \\ \hline
\end{tabular}
\end{table}

\begin{table}[h!]
\caption{Error in molecular diffusivity predictions from the mean-field associating site thermodynamics with cluster effective medium framework. $^a$ Experimental data reported in Ref.~\cite{li2019transport} and Ref.~\cite{kim2021dynamic} at 25$^\circ$C. $^b$ Experimental data reported in Ref.~\cite{horwitz2020mobility} at 25$^\circ$C. $^c$ Experimental data reported in Ref.~\cite{koo2024low} at 25$^\circ$C.}
\label{tab:Diff_Error_ALT}
\label{tab:my-table}
\begin{tabular}{c|ccc|}
\cline{2-4}
    & \multicolumn{3}{c|}{$D_i$} \\ \hline
\multicolumn{1}{|c|}{Water-in-LiTFSI} & \multicolumn{1}{c|}{MAE (m$^2$/s)} & \multicolumn{1}{c|}{MAPE} & Pearson's $r$ \\ \hline
\multicolumn{1}{|c|}{Li$^+$} & \multicolumn{1}{c|}{0.651$\times10^{-10}$} & \multicolumn{1}{c|}{25.8\%} & 0.986  \\ \hline
\multicolumn{1}{|c|}{TFSI$^-$}  & \multicolumn{1}{c|}{0.280$\times10^{-10}$} & \multicolumn{1}{c|}{15.0\%} & 0.989 \\ \hline
\multicolumn{1}{|c|}{Water} & \multicolumn{1}{c|}{0.769$\times10^{-10}$} & \multicolumn{1}{c|}{20.9\%} & 0.994 \\ \hline
\multicolumn{1}{|c|}{Water-in-LiOTf} & \multicolumn{1}{c|}{MAE (m$^2$/s)} & \multicolumn{1}{c|}{MAPE} & Pearson's $r$ \\ \hline
\multicolumn{1}{|c|}{Li$^+$} & \multicolumn{1}{c|}{0.306$\times10^{-10}$} & \multicolumn{1}{c|}{30.2\%} & 0.998 \\ \hline
\multicolumn{1}{|c|}{OTf$^-$} & \multicolumn{1}{c|}{0.0742$\times10^{-10}$} & \multicolumn{1}{c|}{13.2\%} & 0.999 \\ \hline
\multicolumn{1}{|c|}{Water} & \multicolumn{1}{c|}{0.577$\times10^{-10}$} & \multicolumn{1}{c|}{16.7\%} & 0.9996 \\ \hline
\multicolumn{1}{|c|}{ACN-in-LiTFSI (Raman)} & \multicolumn{1}{c|}{MAE (m$^2$/s)} & \multicolumn{1}{c|}{MAPE} & Pearson's $r$ \\ \hline
\multicolumn{1}{|c|}{Li$^+$}    & \multicolumn{1}{c|}{2.880$\times10^{-10}$} & \multicolumn{1}{c|}{43.7\%} & 0.966 \\ \hline
\multicolumn{1}{|c|}{TFSI$^-$}  & \multicolumn{1}{c|}{1.784$\times10^{-10}$} & \multicolumn{1}{c|}{23.8\%} & 0.973  \\ \hline
\multicolumn{1}{|c|}{ACN}   & \multicolumn{1}{c|}{7.354$\times10^{-10}$} & \multicolumn{1}{c|}{34.6\%} & 0.979 \\ \hline
\multicolumn{1}{|c|}{ACN-in-LiTFSI (MD)}    & \multicolumn{1}{c|}{MAE (m$^2$/s)} & \multicolumn{1}{c|}{MAPE} & Pearson's $r$ \\ \hline
\multicolumn{1}{|c|}{Li$^+$}    & \multicolumn{1}{c|}{0.707$\times10^{-10}$} & \multicolumn{1}{c|}{12.5\%} & 0.996 \\ \hline
\multicolumn{1}{|c|}{TFSI$^-$}  & \multicolumn{1}{c|}{3.449$\times10^{-10}$} & \multicolumn{1}{c|}{33.1\%} & 0.997 \\ \hline
\multicolumn{1}{|c|}{ACN}   & \multicolumn{1}{c|}{7.732$\times10^{-10}$} & \multicolumn{1}{c|}{44.0\%} & 0.986 \\ \hline
\end{tabular}
\end{table}

\begin{table}[h!]
\caption{Error in ionic conductivity predictions using the Nernst-Einstein equation and ionic diffusivities from the mean-field associating site thermodynamics with cluster effective medium framework. $^a$ Our experimental data was recorded at room temperature and experimental data reported in Ref.~\cite{li2019transport} at 25$^\circ$C. $^b$ Our experimental data was recorded at room temperature and experimental data reported in Ref.~\cite{koo2024low} at 25$^\circ$C.}
\label{tab:IC_Error}
\begin{tabular}{c|ccc|ccc|}
\cline{2-7}
 &
  \multicolumn{3}{c|}{Ionic Conductivity} &
  \multicolumn{3}{c|}{Ionic Conductivity (Scaled)} \\ \cline{2-7} 
 &
  \multicolumn{1}{c|}{MAE (S/m)} &
  \multicolumn{1}{c|}{MAPE} &
  Pearson's $r$ &
  \multicolumn{1}{c|}{MAE (S/m)} &
  \multicolumn{1}{c|}{MAPE} &
  Pearson's $r$ \\ \hline
\multicolumn{1}{|c|}{\textbf{Water-in-LiTFSI}$^a$} &
  \multicolumn{1}{c|}{1.083} &
  \multicolumn{1}{c|}{28.4\%} &
  0.994 &
  \multicolumn{1}{c|}{0.278} &
  \multicolumn{1}{c|}{11.5\%} &
  0.994 \\ \hline
\multicolumn{1}{|c|}{\textbf{ACN-in-LiTFSI}$^b$} &
  \multicolumn{1}{c|}{3.835} &
  \multicolumn{1}{c|}{283.0\%} &
  0.877 &
  \multicolumn{1}{c|}{0.538} &
  \multicolumn{1}{c|}{49.9\%} &
  0.877 \\ \hline
\multicolumn{1}{|c|}{\textbf{ACN-in-LiTFSI (MD)}$^b$} &
  \multicolumn{1}{c|}{1.163} &
  \multicolumn{1}{c|}{80.9\%} &
  0.988 &
  \multicolumn{1}{c|}{0.142} &
  \multicolumn{1}{c|}{17.9\%} &
  0.988 \\ \hline
\end{tabular}
\end{table}

\begin{table}[h!]
\caption{Error in viscosity predictions using the Stokes-Einstein relationship and cation diffusivity from the mean-field associating site thermodynamics with cluster effective medium framework. $^a$ Experimental data reported in Ref.~\cite{li2019transport} and Ref.~\cite{kim2021dynamic} at 25$^\circ$C. $^b$ Experimental data reported in Ref.~\cite{koo2024low} at 25$^\circ$C and in Ref.~\cite{lundgren2015characterization} at room temperature.}
\label{tab:Visc_Error}
\begin{tabular}{c|ccc|}
\cline{2-4}
 & \multicolumn{3}{c|}{Viscosity} \\ \cline{2-4} 
 & \multicolumn{1}{c|}{MAE (mPa$\cdot$s)} & \multicolumn{1}{c|}{MAPE} & Pearson's $r$ \\ \hline
\multicolumn{1}{|c|}{\textbf{Water-in-LiTFSI}$^a$} & \multicolumn{3}{c|}{} \\ \hline
\multicolumn{1}{|c|}{All Data} & \multicolumn{1}{c|}{13.332} & \multicolumn{1}{c|}{89.2\%} & 0.968 \\ \hline
\multicolumn{1}{|c|}{$\ge$ 7 m} & \multicolumn{1}{c|}{17.756} & \multicolumn{1}{c|}{54.4\%} & 0.959 \\ \hline
\multicolumn{1}{|c|}{\textbf{ACN-in-LiTFSI}$^b$} & \multicolumn{3}{c|}{} \\ \hline
\multicolumn{1}{|c|}{All Data} & \multicolumn{1}{c|}{6.866} & \multicolumn{1}{c|}{119.1\%} & 0.981 \\ \hline
\multicolumn{1}{|c|}{$\ge$ 7 m} & \multicolumn{1}{c|}{22.201} & \multicolumn{1}{c|}{19.0\%} & 0.974 \\ \hline
\multicolumn{1}{|c|}{\textbf{ACN-in-LiTFSI (MD)}$^b$} & \multicolumn{3}{c|}{} \\ \hline
\multicolumn{1}{|c|}{All Data} & \multicolumn{1}{c|}{19.363} & \multicolumn{1}{c|}{242.6\%} & 0.962 \\ \hline
\multicolumn{1}{|c|}{$\ge$ 7 m} & \multicolumn{1}{c|}{52.418} & \multicolumn{1}{c|}{102.0\%} & 0.962 \\ \hline
\end{tabular}
\end{table}

\clearpage

\bibliography{Vib.bib}

\end{document}